\documentclass[fleqn,usenatbib]{mnras}

\usepackage{newtxtext,newtxmath}
\usepackage{graphicx} 
\usepackage{subfigure}
\usepackage[T1]{fontenc}

\DeclareRobustCommand{\VAN}[3]{#2}
\let\VANthebibliography\thebibliography
\def\thebibliography{\DeclareRobustCommand{\VAN}[3]{##3}\VANthebibliography}

\usepackage{array} 
 \usepackage{xcolor}
\usepackage{amsmath}	% Advanced maths commands
\usepackage{multirow}
\usepackage{longtable}
\usepackage{booktabs}
\usepackage{hyperref}
\usepackage{multicol}

\usepackage{bm} %bond
\usepackage{ulem} %del
\title[NO]{The spatial distribution  of NO in massive star-forming regions}

\author[Yijia Liu et al.]{
        \parbox{\textwidth}{Yijia Liu$^{1}$, Junzhi Wang$^{1}$\thanks{E-mail: junzhiwang@gxu.edu.cn}, Siqi Zheng$^{2,3,4}$, Shanghuo Li$^{5}$, Yuqiang Li$^{6}$, Yani Xu$^{1}$, Rui Luo$^{1}$, Zhe Lu$^{7}$, Shaomin Su$^{1}$, Chao Ou$^{1}$, Fu Mo$^{1}$, Juan Li$^{2}$, and Shu Liu$^{8}$}\vspace{0.4cm}\\
 \parbox{\textwidth}{
  $^1$Guangxi Key Laboratory for Relativistic Astrophysics, School of Physical Science and Technology, Guangxi University, Nanning 530004, PR China\\
  $^2$State Key Laboratory of Radio Astronomy and Technology, Shanghai Astronomical Observatory, Chinese Academy of Sciences, 80 Nandan Road, Shanghai 200030, China\\
  $^3$I. Physikalisches Institut, Universit\"{a}t zu K\"{o}ln, Z\"{u}lpicher Str. 77, 50937 K\"{o}ln, Germany\\
  $^4$School of Astronomy and Space Sciences, University of Chinese Academy of Sciences, No. 19A Yuquan Road, Beijing 100049, People's Republic of China\\
  $^5$Key Laboratory of Modern Astronomy and Astrophysics (Nanjing University), Ministry of Education, Nanjing 100023, PR of China\\
  $^6$Korea Astronomy and Space Science Institute, No. 776, Daedeok-daero, Yuseong-gu, Daejeon, Republic of Korea\\
$^7$Department of Electrical and Electronic Engineering, Guilin University of Technology at Nanning, 530001, China\\
  $^8$National Astronomical Observatories, Chinese Academy of Sciences, Beijing 100101, People’s Republic of China
 }}

\date{Accepted XXX. Received YYY; in original form ZZZ}

\pubyear{20XX}

\begin{document}
\label{firstpage}
\raggedbottom
\pagerange{\pageref{firstpage}--\pageref{lastpage}}
\maketitle
\begin{abstract}
Nitric oxide (NO) is an important intermediate
in interstellar nitrogen chemistry and a precursor to other
nitrogen-bearing species, but its spatial distribution in
massive star-forming regions remains poorly constrained.
We mapped nine massive star-forming regions
with the IRAM 30\,m telescope, observing the NO
$J=3/2$--$1/2$ transitions near 150\,GHz, SiO 4--3,
and H$^{13}$CN 2--1. Their spatial distributions and line
profiles were compared to investigate the relationship of NO
with shocked and dense molecular gas.
In eight of the nine sources, the spatial distribution of the NO
$F=5/2^{-}\rightarrow3/2^{+}$ emission differs significantly
from those of SiO 4--3 and H$^{13}$CN 2--1,
with emission-peak offsets, distinct morphologies,
or a larger spatial extent of NO.
Based on these maps, 17 representative positions
were selected for spectral analysis. The two strongest NO
hyperfine transitions, $F=5/2^{-}\rightarrow3/2^{+}$ and
$F=5/2^{+}\rightarrow3/2^{-}$, were detected at all 17 positions,
whereas SiO 4--3 and H$^{13}$CN 2--1 were detected at 15 positions.
Hyperfine-structure fitting indicates that the
NO emission is optically thin. Among the 15 positions where
all three lines are detected, their median full widths at half
maximum (FWHMs) are 3.57, 7.71, and
7.00\,km\,s$^{-1}$, respectively, with NO generally narrower
than the other two lines. These spatial and kinematic
differences suggest that strong shocks are unlikely to
dominate the observed NO emission on the scales probed.
A substantial fraction of the NO emission appears to arise
from less dynamically disturbed molecular gas, although a
local contribution from shock-related chemistry cannot be
excluded.
 
\end{abstract}


%%%%%%%%%%%%%%%%%%%%%%%%%%%%%%%%%%%%%%%%%%%%%%%%%%

%%%%%%%%%%%%%%%%% BODY OF PAPER %%%%%%%%%%%%%%%%%%

\section{Introduction} \label{sec:intro}
Nitrogen  is one of the most abundant elements in the  interstellar medium (ISM) and plays a fundamental role in  interstellar chemistry and the formation of complex molecules.
Despite its importance, the dominant nitrogen reservoirs in molecular clouds remain poorly constrained.
 Atomic nitrogen (N) and molecular nitrogen (N$_2$), which are expected to contain most of the elemental nitrogen, are difficult to be observed directly under typical molecular cloud conditions.
 Consequently, the total gas-phase nitrogen abundance remains uncertain \citep{2018MNRAS.474.5694C}.
 Nitrogen-bearing species such as NH$_3$  and N$_2$H$^+$    are commonly used as proxies  to trace the  nitrogen reservoir in dense star-forming gas. 
However, their abundances  can be strongly influenced by  depletion onto dust grains and  by hydrogenation processes \citep{2018MNRAS.474.5694C}. 
In contrast, nitric oxide (NO) occupies a unique position in the nitrogen chemical network. As an important intermediate in nitrogen chemistry, NO is closely linked to the conversion between atomic and molecular nitrogen and can serve as a valuable tracer of nitrogen cycling in the ISM. In addition, NO has been proposed as a key precursor to more complex nitrogen-bearing molecules \citep{2001ApJ...561..244H,2014PCCP...16.8257M}.

NO (also referred to as nitrogen monoxide or the nitrosyl radical) was first detected by \cite{1978ApJ...224L..73L} toward the Sagittarius B2 region, an active star-forming region hosting hydroxyl (OH) masers, using the 11 m Kitt Peak radio telescope at frequencies of 150.2 and 150.5 GHz. 
In circumstellar oxygen-rich envelopes, its relative abundance can reach up to $10^{-6}$ \citep{2015A&A...575A..84V}, while in prestellar cores with significant gas depletion, it remains at the level of $(1$--$3) \times 10^{-8}$ \citep{2007A&A...462..221A}. In dark and warm molecular clouds, the abundance of NO relative to H$_2$ typically  ranges from $\sim10^{-9}$ to $\sim10^{-7}$ \citep{1986A&A...164..116P, 1990ApJ...359..121M, 1992A&A...266..463G}.
In addition, NO has  been detected in the  OMC-1 \citep{1986ApJS...60..357B},  in thermal emission toward evolved stars \citep{2013A&A...560L...2Q}, and in  various star-forming regions \citep{1991ApJ...373..535Z, 2014ApJ...795...40C}.

NO plays a crucial role in the nitrogen chemical network and contributes to the formation of N$_2$, one of the major nitrogen reservoirs in the ISM \citep{2010A&A...513A..41H}.
Compared to other N-bearing species such as NH, NH$_2$, and NH$_3$, NO  exhibits  relatively simple chemistry. 
As a relatively abundant nitrogen-bearing molecule in the ISM, NO can form
through the neutral--neutral reactions
$\mathrm{N + OH \rightarrow NO + H}$ and
$\mathrm{NH + O \rightarrow NO + H}$, both of which are included in
the KIDA and UDfA astrochemical databases
\citep{wakelam2012kinetic,mcelroy2013umist}.
NO is destroyed through $\mathrm{N + NO \rightarrow N_2 + O}$
\citep{1992A&A...266..463G}.
Therefore, the abundance of NO is largely governed by the availability of atomic nitrogen in the gas phase.
NO  can serve as an   important  tracer of  the nitrogen cycling \citep{2010A&A...513A..41H}  and of  the  oxygen budget  in molecular clouds \citep{2014ApJ...793..111C} . 
In addition, \cite{2016MNRAS.460.4297F}  showed that NO plays a key role in the formation of hydroxylamine (NH$_2$OH),  an important intermediate in chemical pathways that may ultimately lead to the synthesis of amino acids.

 Although many previous NO studies have relied on single-point
observations, \citet{2001ApJ...561..244H} mapped the
NO $J=3/2$--$1/2$ ($F=5/2^{-}\rightarrow3/2^{+}$) transition
near 150.176\,GHz and the N$_2$O 6-5  transition across
the Sgr B2 complex. They found that  the NO emission extended
over an area of approximately $2'\times5'$ and exhibited a spatial distribution broadly
similar to that of HNO, whereas N$_2$O was concentrated near
Sgr B2(N). Nevertheless, mapping studies of NO remain limited, particularly
studies examining how NO emission is spatially related to shocked
and dense gas across multiple massive star-forming regions.
Earlier observations have suggested that NO can be enhanced
in shocked gas in some environments, whereas NO depletion has been
reported in dense gas 
\citep{1991ApJ...373..535Z,2010A&A...513A..41H,2018MNRAS.474.5694C}.
A recent single-point survey toward 36 massive star-forming regions
with known SiO emission detected NO in 28 sources and found no strong
observational evidence that NO enrichment is dominated by shock
chemistry \citep{2026A&A...712A.127S}. The correlations between NO
and SiO were comparable to those between NO and other molecular
tracers, suggesting that the observed NO enhancement does not
necessarily require strong shock activity. However, single-point
observations cannot determine how NO emission is spatially related
to shocked and dense gas.

Mapping observations therefore provide a direct way to investigate whether NO is associated with shocked gas, dense cores, or more extended molecular material.
Such information is essential for understanding the physical origin of NO emission and its role in interstellar nitrogen chemistry.
To address this issue, we carried out OTF mapping observations of NO, SiO 4--3, and H$^{13}$CN 2--1 toward nine massive star-forming regions with known shock activity using the IRAM 30 m telescope. SiO 4--3 is widely used as a tracer of shocked gas \citep{1989ApJ...343..201Z}, while H$^{13}$CN 2--1 traces relatively dense molecular gas \citep{1991A&A...245..457M}. By comparing the spatial distributions of NO, SiO 4--3, and H$^{13}$CN 2--1, we aim to constrain the origin of NO in massive star-forming regions.

 In this study, the observations  are described in Section \ref{sec:obs}. Section \ref{sec:results} presents the results. The discussion is given  in Section \ref{sec:discussion}, and the conclusions are summarized in Section \ref{sec:summary}.

\section{Observations and data reduction}
\label{sec:obs}
\begin{figure}
\centering
\includegraphics[width=0.44\textwidth]{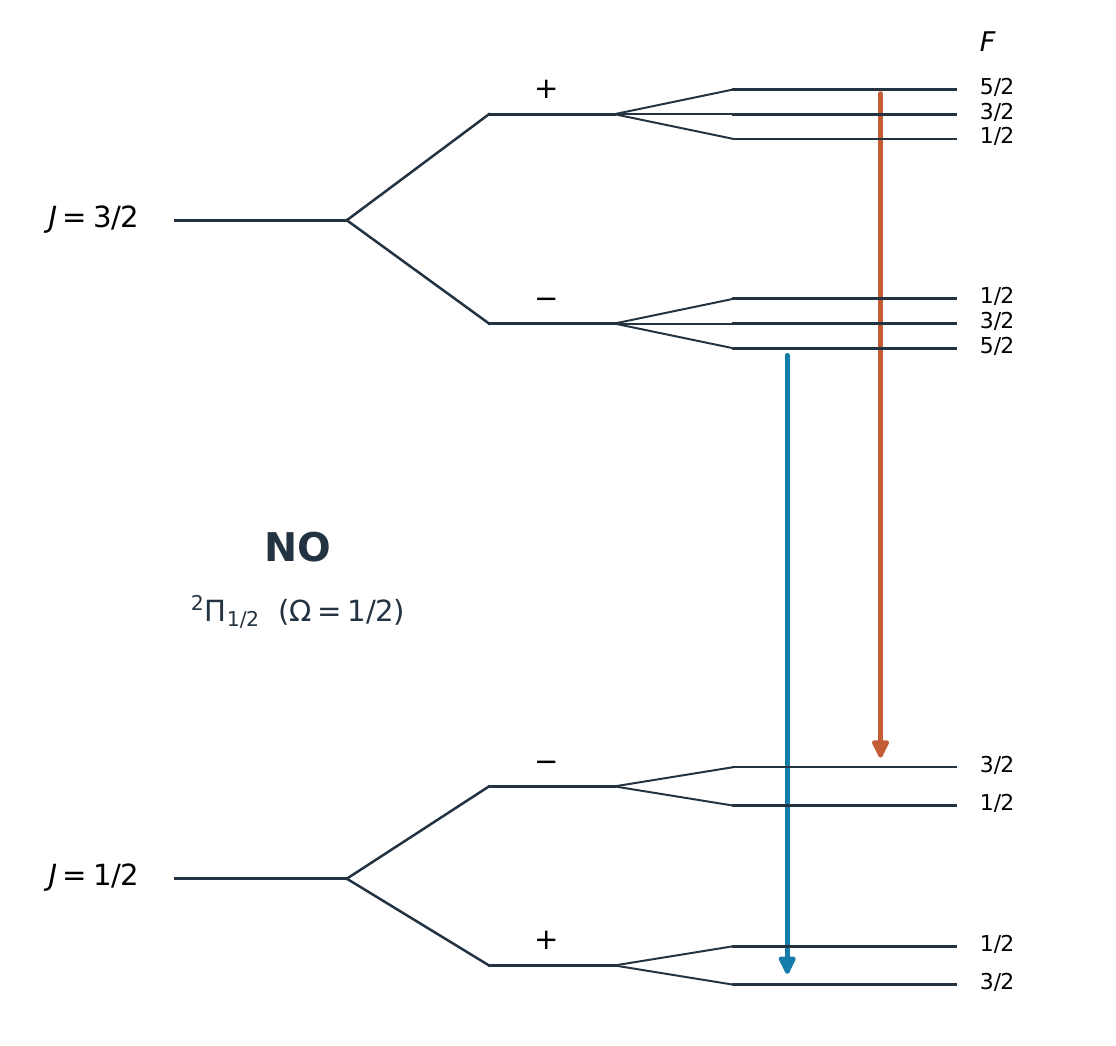} 
\caption{Schematic energy-level diagram of the NO
$J=3/2$--$1/2$ transition in the
$^{2}\Pi_{1/2}$ ($\Omega=1/2$) spin--orbit ladder.
Each rotational level is split into two components of opposite parity
($+$ and $-$), which are further split into hyperfine levels labelled
by the quantum number $F$. The blue and orange arrows indicate the
$F=5/2^{-}\rightarrow3/2^{+}$ and
$F=5/2^{+}\rightarrow3/2^{-}$ transitions, respectively.
The level spacings are not drawn to scale.}
\label{fig:NO_levels}      
\end{figure}

 On-the-fly (OTF) mapping observations of nine massive star-forming regions were carried out in December 2024 with the IRAM 30\,m telescope at Pico Veleta, Spain (project ID: 151-24, PI: Shanghuo Li). 
 These sources were selected based on their known shocked gas components \citep{2019ApJ...878...29L} and on  NO peak emission exceeding 0.08 K derived  from  single-point observations with the ARO 12\,m  telescope  \citep{2026A&A...712A.127S}.
The 2\,mm (E1) band of the Eight Mixer Receiver (EMIR) was used
together with the Fast Fourier Transform Spectrometer (FTS200)
backend, providing a total bandwidth of $2\times8$\,GHz in dual
polarization.
 The spectral lines of $\text{NO}\ ^2\Pi_{1/2}$ ($J = 3/2 {-} 1/2$) at $\sim$  150\,GHz, SiO 4--3 at 173.68831 GHz and H$^{13}$CN 2--1 at 172.67785 GHz were covered by the observations and used in our scientific analysis.
The NO lines near 150\,GHz arise from the
$J=3/2-1/2$ transition in the
$^{2}\Pi_{1/2}$ ($\Omega=1/2$) spin--orbit ladder.
Lambda doubling splits each rotational level into
opposite-parity ($+$ and $-$) components, giving rise to
the $-\rightarrow+$ and $+\rightarrow-$ transitions,
each with five hyperfine components
\citep{1992A&A...266..463G}. The corresponding energy-level diagram is shown in Fig.~\ref{fig:NO_levels}.
The H$^{13}$CN $J=2-1$ transition also consists of six hyperfine
components, primarily due to the nuclear quadrupole interaction of
$^{14}$N \citep{Fuchs2004}. These components may blend in the
observed spectra and should be considered when comparing the
H$^{13}$CN line profile with those of NO and SiO.
 Table \ref{table:source1} lists  the spectroscopic parameters of the NO, SiO, and H$^{13}$CN lines, obtained   from  the Cologne Database for Molecular Spectroscopy  ({\sc CDMS})\footnote{https://cdms.astro.uni-koeln.de/classic} \citep{2005JMoSt.742..215M, 2015JMoSp.310...92M}. %The observational details of the target sources are summarized in Columns 1-3 of Table \ref{tab-2}.
 
 The typical system temperature ($T_{\rm sys}$) was approximately
166.7\,K in the 2\,mm band, resulting in an rms noise level of
approximately 0.03\,K    at a velocity resolution of
$0.39\,{\rm km\,s^{-1}}$.  
Pointing was checked every 2\,hours with nearby strong quasars. 
 The focus was   calibrated every four hours during the  observation, as well as at sunrise and   sunset. The antenna temperature ($T_{\rm A}^{\ast}$) was converted to the main-beam brightness temperature ($T_{\rm mb}$) using $T_{\rm mb}$= $T_{\rm A}^{\ast}\cdot F_{\rm eff}/B_{\rm eff}$, where the forward efficiency $F_{\rm eff}$  and beam efficiency $B_{\rm eff}$  are  0.93 and  0.57, respectively,  for the 2\,mm band.\footnote{
\url{https://publicwiki.iram.es/Iram30mEfficiencies}.}
 After regridding the OTF data with a pixel size of $6''$, the
resulting maps have a spatial resolution of approximately
$18''$ at 150\,GHz.
 %The OTF maps were sampled at approximately $3.5''$ along the scan direction, with a spacing of $6''$ between adjacent scan rows. The spectra were subsequently regridded onto maps with a pixel size of $6''$.
 
The observational  data were processed using the  {\sc CLASS}  package within  the  {\sc GILDAS}  software \footnote{http://www.iram.fr/IRAMFR/GILDAS}.
 For each spectral line in  each source, we first took a quick look at the velocity ranges in the spectral emission region.
 These velocity ranges were excluded from the baseline fitting using the SET WINDOW command in CLASS, and a first-order baseline was then subtracted.
 Subsequent to baseline correction, we utilized the   print area  function in {\sc CLASS} to compute the velocity-integrated intensities for each pixel, yielding spatial distribution maps for each observed line.
Table~\ref{table:source2} lists the source names, coordinates, rms noise levels, mapping sizes, and systemic velocities ($v_{\rm lsr}$) of the nine massive star-forming regions.

\begin{table}
\setlength{\tabcolsep}{3.4pt}
\caption{Spectroscopic parameters of the observed NO
$^{2}\Pi_{1/2}$ ($J=3/2$--$1/2$), SiO 4--3, and
H$^{13}$CN 2--1 transitions.}
\label{table:source1}
\begin{tabular}{cccccc}
\hline\hline
Molecular & Rest Freq.   & Transition & $A_{ij}$ & $g_u$ &$\mathrm{E}_{\mathit{u}}$\\
  & (GHz) &   & ($s^{-1}$) & & (K) \\
\hline
NO $\Pi^+$ 
& 150.17648$^*$ & $F = 5/2^{-} \rightarrow 3/2^{+}$ & $3.31 \times 10^{-7}$ & 6 & 7.21\\  
& 150.19876 & $F = 3/2^{-}\rightarrow1/2^{+}$ & $1.84 \times 10^{-7}$  & 4 & 7.21\\  
& 150.21873 & $F = 3/2^{-}\rightarrow3/2^{+}$ & $1.47 \times 10^{-7}$  & 4 & 7.21 \\      
& 150.22566 & $F = 1/2^{-}\rightarrow1/2^{+}$ & $2.94 \times 10^{-7}$ & 2 & 7.21  \\       
& 150.24564 & $F = 1/2^{-}\rightarrow 3/2^{+}$ & $3.68 \times 10^{-8}$  & 2 & 7.21  \\      
NO $\Pi^-$
& 150.37530 & $F = 1/2^{+} \rightarrow3/2^{-}$ & $3.70 \times 10^{-8}$  & 2 & 7.24 \\      
& 150.43912 & $F = 3/2^{+} \rightarrow3/2^{-}$ & $1.48 \times 10^{-7}$  & 4 & 7.24  \\      
& 150.54652 $^*$ & $F = 5/2^{+}\rightarrow3/2^{-}$ & $3.33 \times 10^{-7}$  & 6 & 7.25 \\  
& 150.58056 & $F = 1/2^{+}\rightarrow1/2^{-}$ & $2.96 \times 10^{-7}$  & 2 & 7.24 \\       
& 150.64434 & $F = 3/2^{+}\rightarrow1/2^{-}$ & $1.85 \times 10^{-7}$  & 4 & 7.24  \\     
SiO &
173.68831 &
$J=4-3$ &
$2.60\times10^{-4}$ &
9 &
20.84\\

H$^{13}$CN &
172.67785 &
$J=2-1$ &
$2.14\times10^{-4}$ &
5 &
12.4\\
 
\hline\hline
\end{tabular}
\end{table}

\section{Results} \label{sec:results}
Based on the velocity-integrated intensity maps of NO, SiO 4--3,
and H$^{13}$CN 2--1, we selected two positions in each of eight
sources, one at the NO emission peak and the other at the
SiO/H$^{13}$CN emission peak. Only one position was selected
toward W51M, resulting in a total of 17 positions across the
nine sources for further analysis. Both NO
($J=3/2-1/2$) hyperfine transitions,
$F=5/2^{-}\rightarrow3/2^{+}$ and
$F=5/2^{+}\rightarrow3/2^{-}$, were detected at all
17 positions, whereas SiO 4--3 and H$^{13}$CN 2--1 were
detected at 15 positions. The detection results are summarised
in Table~\ref{table:NO_detection}.

 \subsection{Optical depth of the NO hyperfine transitions} 
\label{sec: Line ratios} 
 We used the relative intensities of the hyperfine components to assess the optical depth of the NO emission. 
Figure~\ref{HFS} presents an example of the NO ($^{2}\Pi_{1/2}$) spectrum toward NGC~7538, averaged over the region marked by the blue box. $\Lambda$-doubling splits each rotational level into
two components of opposite parity, resulting in two groups of
hyperfine transitions for the $J=3/2$--$1/2$ transition, with five
hyperfine components in each group. The $+\rightarrow-$ group
comprises the $F=5/2^{+}\rightarrow3/2^{-}$,
$F=3/2^{+}\rightarrow1/2^{-}$,
$F=3/2^{+}\rightarrow3/2^{-}$,
$F=1/2^{+}\rightarrow1/2^{-}$, and
$F=1/2^{+}\rightarrow3/2^{-}$ transitions. The
$-\rightarrow+$ group comprises the
$F=5/2^{-}\rightarrow3/2^{+}$,
$F=3/2^{-}\rightarrow1/2^{+}$,
$F=3/2^{-}\rightarrow3/2^{+}$,
$F=1/2^{-}\rightarrow1/2^{+}$, and
$F=1/2^{-}\rightarrow3/2^{+}$ transitions. All ten hyperfine
components were included simultaneously in the hyperfine-structure
fitting.

 Under optically thin conditions and assuming local thermodynamic equilibrium (LTE), the expected relative intensity ratios of   the five hyperfine components within each
$\Lambda$-doublet group are approximately 250:93:74:74:9 \citep{1992A&A...266..463G}. 
We estimated the optical depth of NO   ($^2\Pi_{1/2}$, $J = 3/2 - 1/2$)   transition by simultaneously fitting all ten hyperfine components using the HFS method in CLASS, which is part of the GILDAS  software  package. 
This method assumes that all hyperfine components  have the same excitation temperature and line width, with their frequency separations fixed to laboratory values. 
The optical depths derived from the CLASS HFS fitting are close to $\tau \sim 0.1$ for all sources. Therefore, although the exact optical depths cannot be accurately constrained, the results indicate that the observed NO ($^2\Pi_{1/2}$) transitions are optically thin.

  \begin{figure}
\centering
\includegraphics[width=0.48\textwidth]{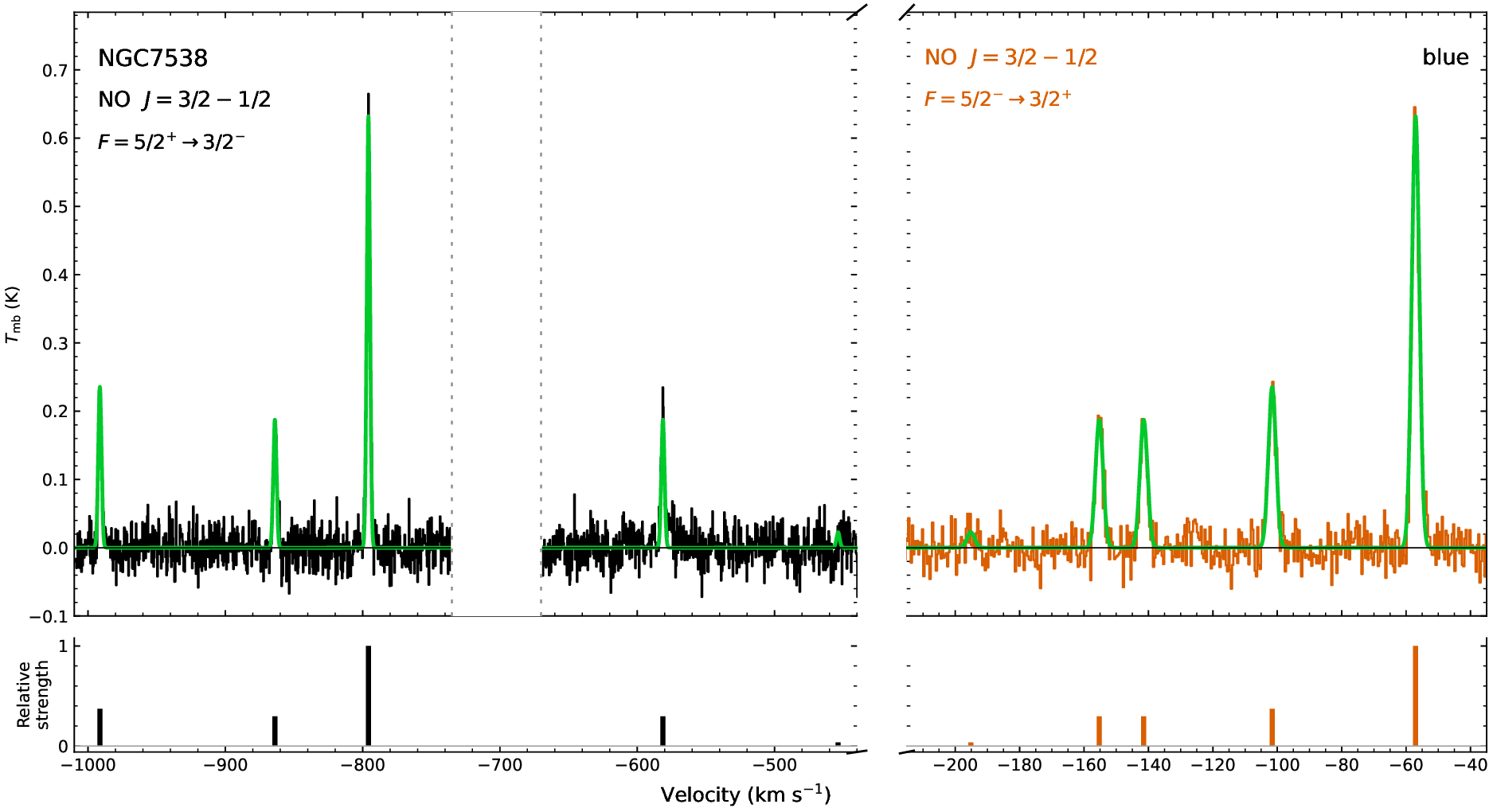} 
\caption{Observed spectra of the NO $J=3/2$--$1/2$ transition toward
NGC~7538, averaged over the region marked by the blue box. The black
and orange spectra show the $+\rightarrow-$ and $-\rightarrow+$
$\Lambda$-doublet groups, respectively, while the green curves
represent the best-fitting hyperfine-structure model. All ten
hyperfine components were fitted simultaneously, and their relative
intensities are shown in the lower panels using the corresponding
colours.}
\label{HFS}      
\end{figure}

\subsection{Spatial distribution of  NO, SiO, and H$^{13}$CN  lines}
 \label{sec:spatial distribution}

 \begin{figure*} 
\centering 
\addtocounter{figure}{0} 
\subfigure[]{ 
\label{fig1:a} 
\includegraphics[width=0.35\textwidth]{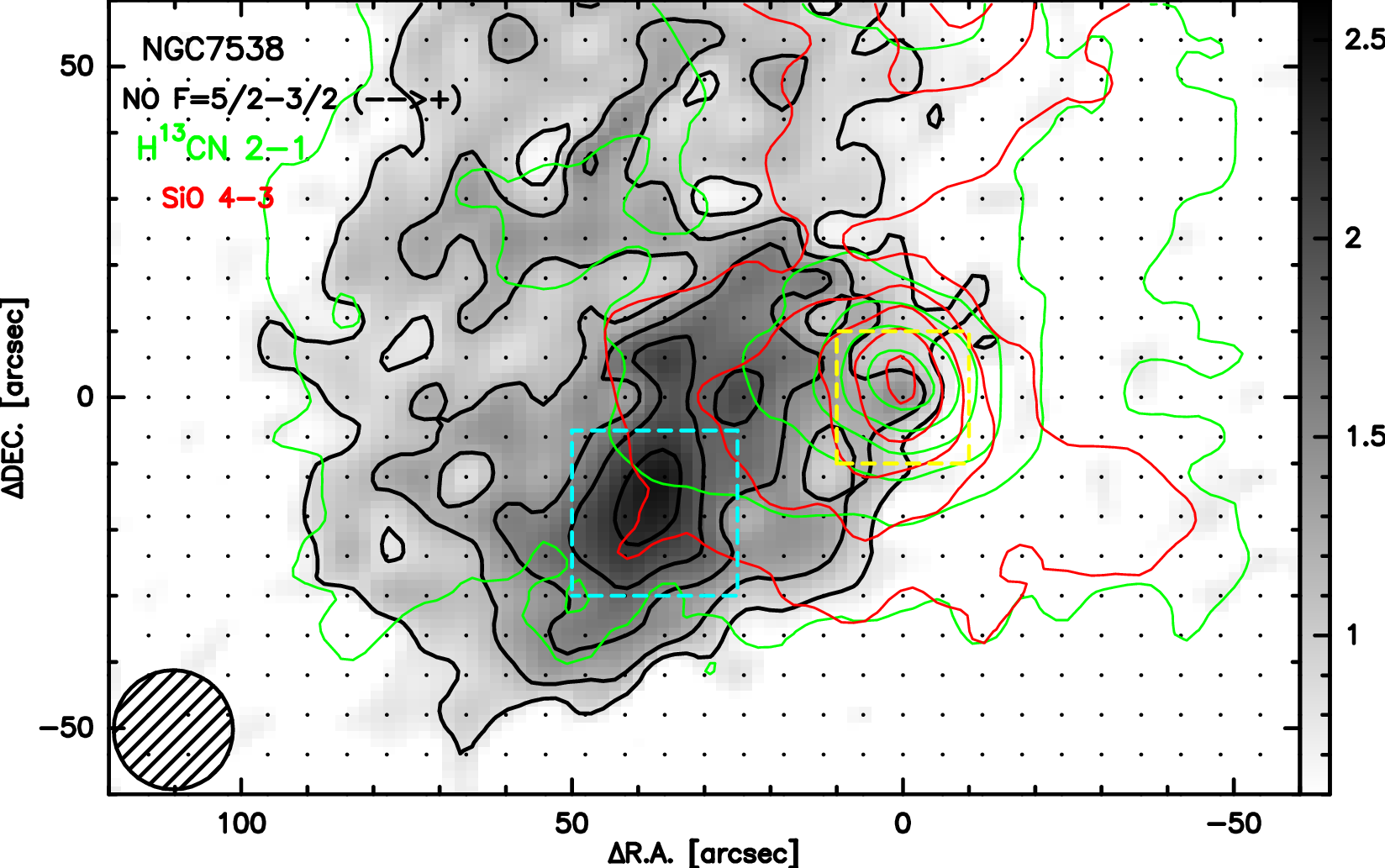} 
} 

\subfigure[]{ 
\label{fig1:b} 
\includegraphics[width=0.35\textwidth]{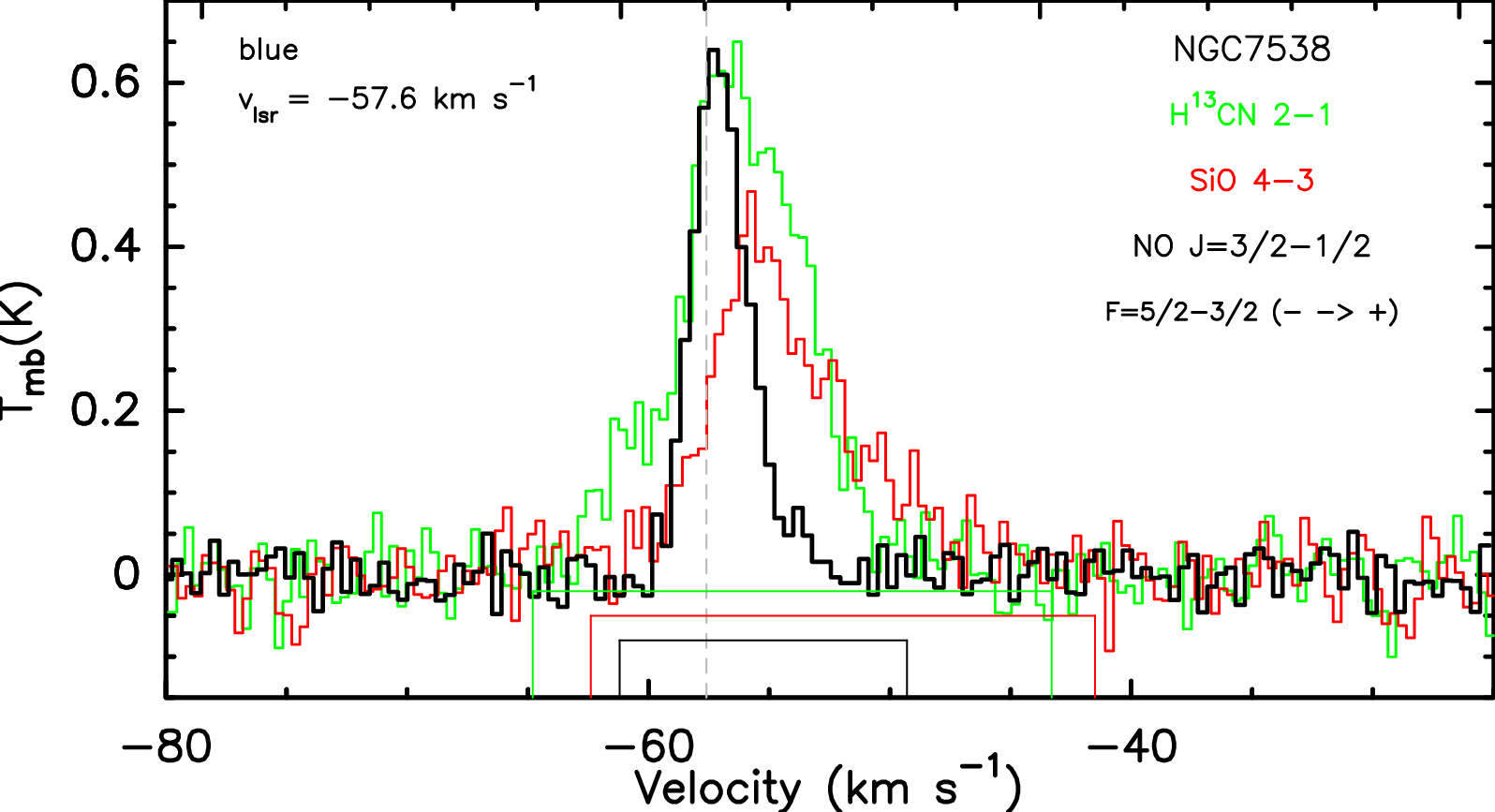} 
} 
\subfigure[]{ 
\label{fig1:c} 
\includegraphics[width=0.35\textwidth]{
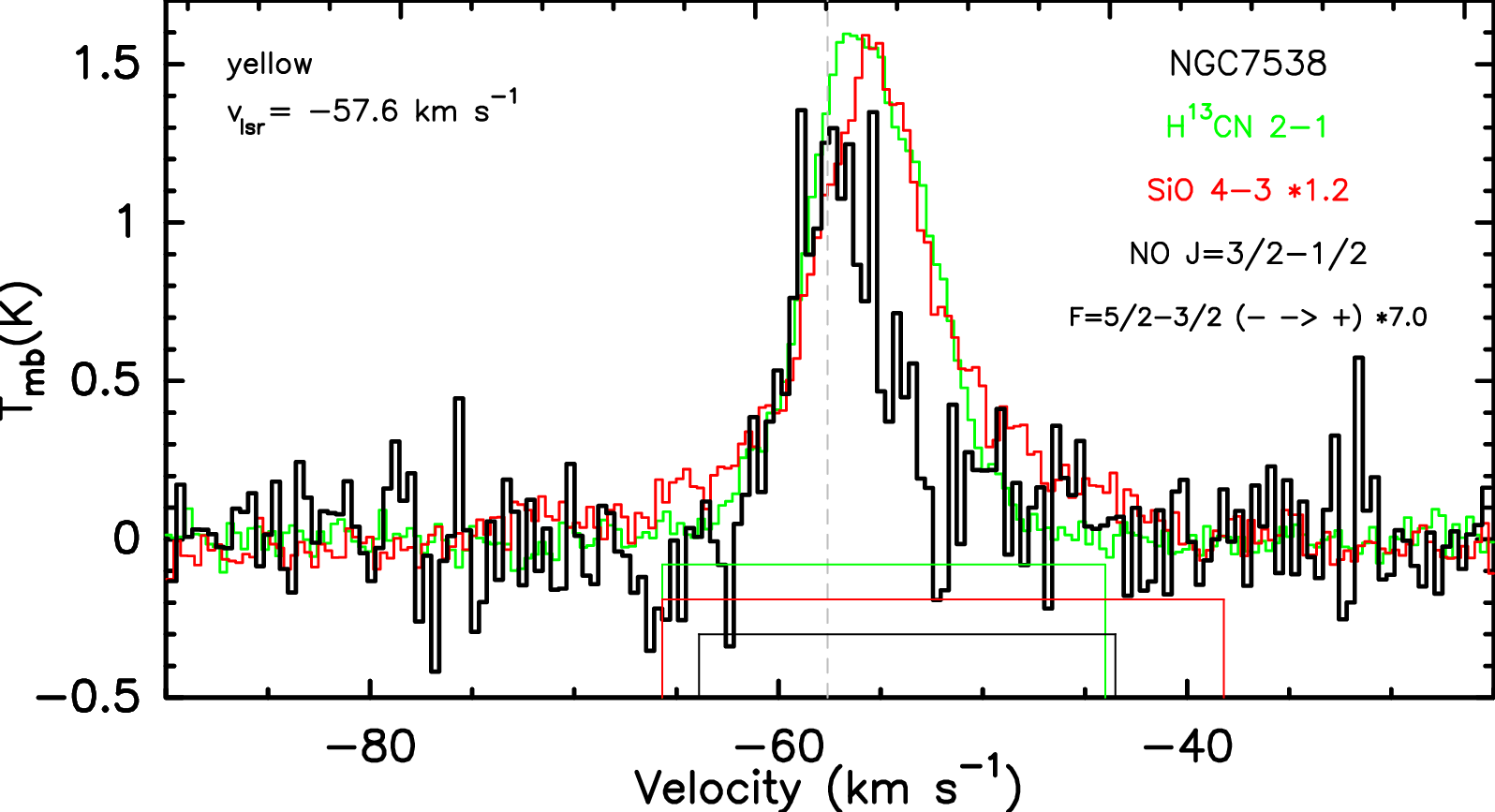} 
} 
\subfigure[]{ 
\label{fig1:d} 
\includegraphics[width=0.35\textwidth]{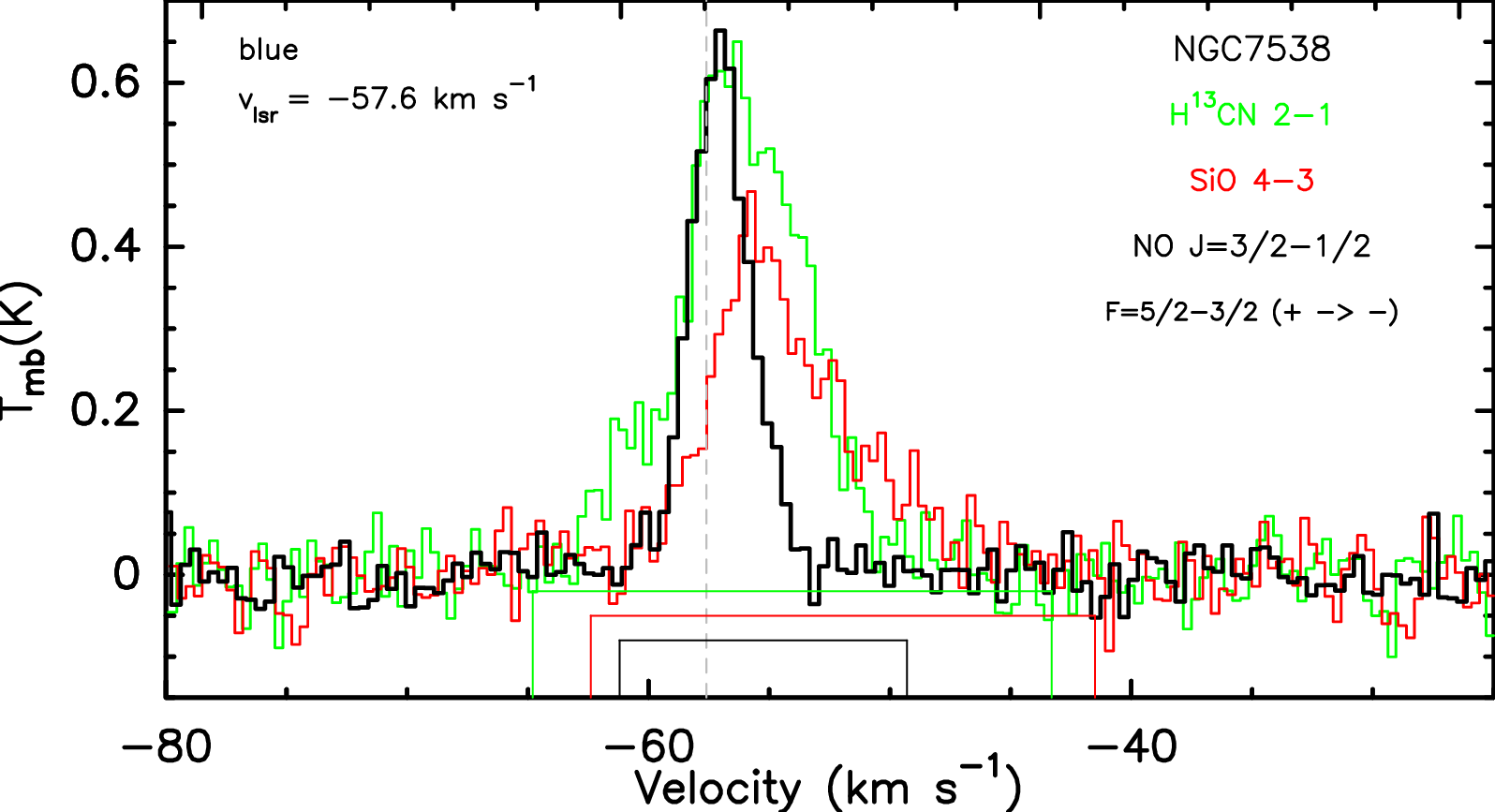} 
} 
\subfigure[]{ 
\label{fig1:e} 
\includegraphics[width=0.35\textwidth]{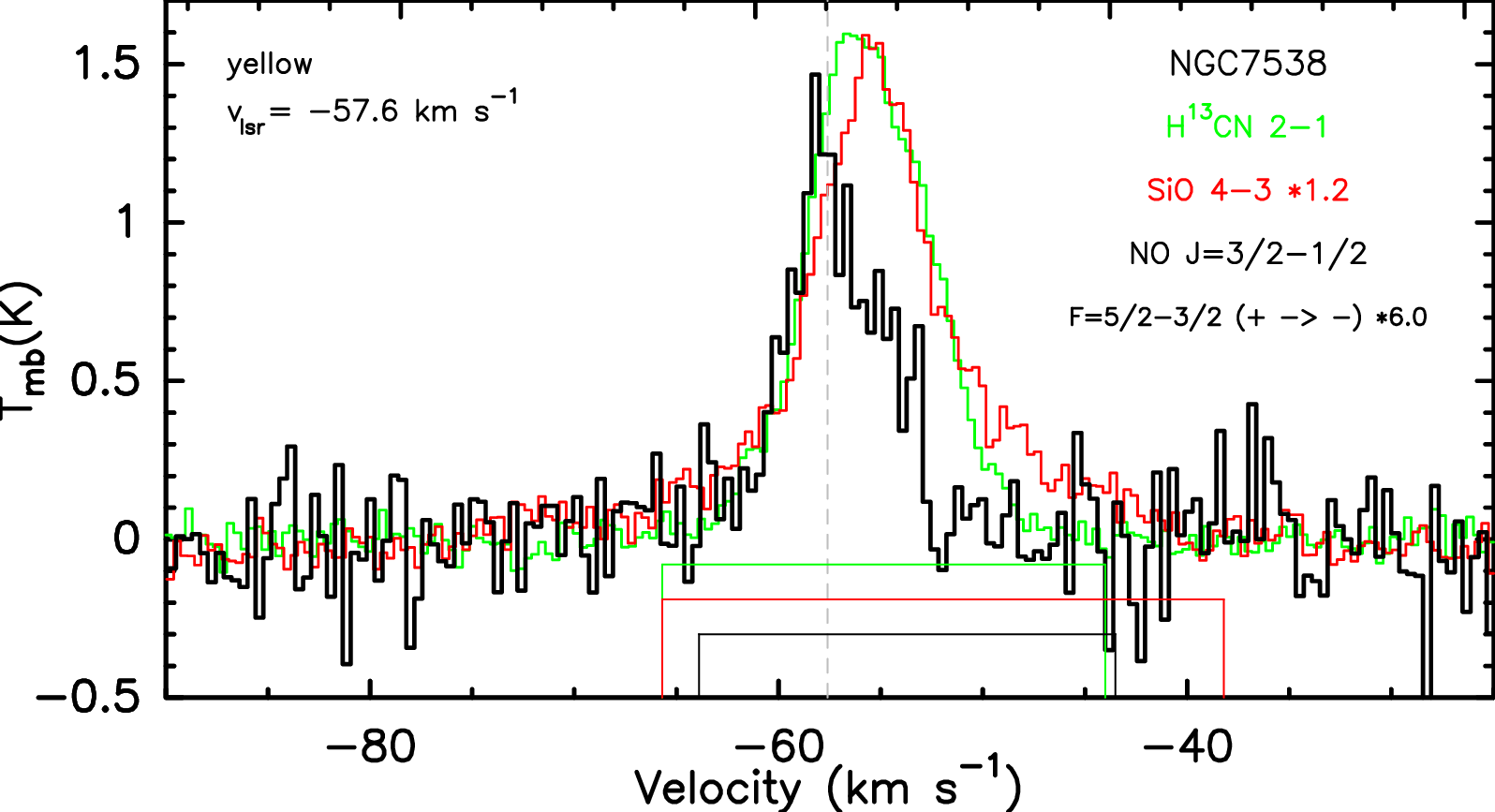} 
} 
\caption{Velocity-integrated intensity maps and
spatially averaged spectra of NO, SiO 4--3, and H$^{13}$CN 2--1
in NGC~7538.
(a) SiO 4--3 (red contours) and H$^{13}$CN 2--1 (green contours)
overlaid on the NO $F=5/2^{-}\rightarrow3/2^{+}$ map
(black contours and grey scale).
The grey-scale bar is in units of K\,km\,s$^{-1}$.
The blue and yellow boxes mark the regions over which the spectra
in panels (b, d) and (c, e), respectively, were averaged.
Panels (b) and (c) show the NO line at 150.17648\,GHz
($-\rightarrow+$), together with SiO 4--3 and H$^{13}$CN 2--1,
averaged over the blue and yellow boxes, respectively.
Panels (d) and (e) show the corresponding spectra using the NO
line at 150.54652\,GHz ($+\rightarrow-$) instead.
The systemic velocity of NGC~7538 is
$v_{\rm lsr}=-57.6$\,km\,s$^{-1}$ and is indicated by the grey
dashed vertical line in each spectral panel.
The coloured brackets beneath the spectra indicate the velocity
ranges used for integration, with each colour matching the
corresponding molecular line.
The mapping parameters are listed in Table~\ref{table:step}.}
\label{NGC7538-eg} 
\end{figure*}

 We mapped nine massive star-forming regions to investigate the
spatial distributions of NO, SiO 4--3, and H$^{13}$CN 2--1.
For each source, we first compared the two strongest NO   $J = 3/2 - 1/2$ hyperfine transitions, $F=5/2^{-}\rightarrow3/2^{+}$ at 150.17648 GHz and $F=5/2^{+}\rightarrow3/2^{-}$ at 150.54652 GHz, in terms of their emission-peak positions and line profiles. Within the angular resolution and sensitivity of our observations, the two transitions exhibit consistent peak positions and similar spectral profiles, with no significant differences identified. Since each  transition has a sufficient signal-to-noise ratio, we use only the velocity-integrated intensity of the NO $F=5/2^{-}\rightarrow3/2^{+}$ transition at 150.17648 GHz to characterise the spatial distribution of NO in the subsequent analysis. For brevity, the emission   traced by this
transition and  its velocity-integrated intensity map   are hereafter referred to as the ``NO emission'' and ``NO map'', respectively, unless otherwise stated.
Velocity-integrated intensity maps were produced for all
sources. The NO maps are   shown as grey-scale images and black contours,
while the SiO 4--3 and H$^{13}$CN 2--1 emission is shown as red and green
contours, respectively.
 The map of NGC 7538 is presented in Fig.~\ref{NGC7538-eg} as a representative example, while the remaining maps are shown in Appendix~\ref{Appendix-1}. The contour levels and mapping parameters are summarised in Table~\ref{table:step}.

The emission structures are asymmetric and spatially resolved in all
nine sources.
  Significant differences are found  between the spatial distribution of NO and
those of SiO 4--3 and H$^{13}$CN 2--1   in eight of the
nine sources, with ON1 being the only source that does not show a
clear distinction. These differences are manifested as spatial
offsets between the emission peaks, differences in morphology, or
a larger spatial extent of the NO emission. In particular, NO is
clearly more extended than both SiO 4--3 and H$^{13}$CN 2--1
toward G081.71+00.55, G121.30+0.66, and G31.41+0.31. Toward
G081.76+00.59 and NGC7538, NO is more extended than SiO 4--3,
but has a spatial extent comparable to that of H$^{13}$CN 2--1.
The spatial distribution properties are summarised in Table~\ref{table:distribution_NO}.
 
{\itshape NGC7538}: 
Strong emission is detected in all lines, all of which show well-resolved spatial structures.
The NO emission peak is located at approximately ($40''$, $-20''$), significantly offset from the SiO 4--3 and H$^{13}$CN 2--1 peaks, which both lie close to ($0''$, $0''$).
In addition, the NO emission is considerably more extended than the SiO 4--3 emission and is comparable in extent to H$^{13}$CN 2--1.

{\itshape G081.71+00.55}:    
All lines exhibit  an overall south-to-north morphology. 
However, NO map extends across nearly the entire mapped region ($\sim180''$), whereas SiO 4--3 and H$^{13}$CN 2--1 are more concentrated. The NO emission peak is clearly displaced from the SiO 4--3 and H$^{13}$CN 2--1 peaks, highlighting a marked difference between the spatial distribution of NO and those of the other two tracers.

 {\itshape G081.76+00.59}: 
  All three molecular tracers are detected and display distinct spatial morphologies. The NO emission peak is located near ($-10''$, $-30''$), whereas the SiO 4--3 and H$^{13}$CN 2--1 peaks are found closer to ($0''$, $20''$). Both NO map and H$^{13}$CN 2--1 show extended north–south structures, although their peak locations differ significantly.

{\itshape G121.30+0.66}: 
The NO emission is clearly detected and extends from the south-east to the north-west across the mapped region. In contrast, the SiO 4--3 and H$^{13}$CN 2--1 emission is concentrated toward the source centre, where both tracers exhibit a broadly similar ring-like morphology. Compared with SiO 4--3 and H$^{13}$CN 2--1, NO map shows a substantially more extended distribution, suggesting that it traces a different physical component within the source.

{\itshape  W43Main3}: 
The emission from all three tracers extends approximately along a south-west to north-east direction. Nevertheless, the NO map morphology differs from those of SiO 4--3 and H$^{13}$CN 2--1. The NO emission peak is located at approximately ($15''$, $30''$), whereas the SiO 4--3 and H$^{13}$CN 2--1 peaks are centred near ($0''$, $10''$).
    
   {\itshape  G31.41+0.31}:  
The NO emission exhibits a spatial distribution markedly different from those of SiO 4--3 and H$^{13}$CN 2--1. The NO emission extends predominantly northward from the source centre over a projected scale of approximately $80''$, whereas the SiO 4--3 and H$^{13}$CN 2--1 emission is concentrated toward the central region and displays a ring-like morphology. The contrasting distributions indicate that NO traces a more extended gas component than either the shocked gas traced by SiO or the dense gas traced by H$^{13}$CN.

Overall, the observed spatial offsets and
morphological differences, together with the larger spatial extent
of NO $F=5/2^{-}\rightarrow3/2^{+}$ emission in several sources,
indicate that NO traces a gas component distinct from the shocked
and dense gas traced by SiO 4--3 and H$^{13}$CN 2--1.

\subsection{Observed spectra and line properties of  NO, SiO, and H$^{13}$CN} 
\label{sec: 3.3} 
 A total of 17 positions were identified across the nine mapped
sources. Spatially averaged spectra were extracted
at each position. Single-component Gaussian fits were used to obtain
a consistently defined characteristic FWHM for comparison among the
three molecular tracers. Although several SiO and H$^{13}$CN profiles
deviate from a single-Gaussian shape because of multiple or blended
velocity components, the Gaussian fits were retained to provide
characteristic linewidths. For these non-Gaussian profiles, the
velocity-integrated intensities were measured directly using the
\texttt{PRINT AREA} command in {\sc CLASS}, rather than being derived
from the Gaussian fits. The corresponding entries are marked with a
superscript ``a'' in Table~\ref{table:Observed date_NO}.

The two   NO ($J = 3/2 - 1/2$) hyperfine transitions,  $F = 5/2^{+}\rightarrow3/2^{-}$ and $F = 5/2^{-}\rightarrow3/2^{+}$,  exhibit comparable integrated intensities, as illustrated by the spectra shown in Fig.~\ref{NGC7538-eg}. For clarity, only the $F = 5/2^{-} \rightarrow 3/2^{+}$ transition is presented for the remaining sources.
Both NO hyperfine transitions are detected at all 17 selected positions. In contrast, SiO 4--3 and H$^{13}$CN 2--1 are not detected toward the blue-box positions in ON1 and G31.41+0.31, but are detected at all other positions.
For positions where  SiO  4--3 and $\mathrm{H}^{13}\mathrm{CN}\ 2$--$1$ are  not detected, $3\sigma$ upper limits of $\int T_{\rm mb}\,\mathrm{d}v$ are calculated using the formula $ 3\ \mathrm{rms}\ \sqrt{\delta v \cdot \Delta v}\ $, where $\delta v$ denotes the velocity resolution, $\Delta v$ represents the line width in $\mathrm{km}\ \mathrm{s}^{-1}$, and $\mathrm{rms}$ corresponds to the root mean square value per channel of the spectrum.

 Table~\ref{table:Observed date_NO} summarises the spectral parameters
at the 17 selected positions, including the source names, molecular
transitions, velocity-integrated intensities, full width at half
maximum (FWHM), and peak temperatures ($T_{\rm peak}$).
For the NO $F=5/2^{-}\rightarrow3/2^{+}$ transition, the integrated
intensity ranges from $0.40\pm0.03\,{\rm K\,km\,s^{-1}}$ at the
yellow position of G121.30+0.66 to
$2.93\pm0.12\,{\rm K\,km\,s^{-1}}$ toward W51M. Similarly, for
the NO $F=5/2^{+}\rightarrow3/2^{-}$ transition, the integrated
intensity ranges from $0.34\pm0.02\,{\rm K\,km\,s^{-1}}$ at the
yellow position of G121.30+0.66 to
$3.37\pm0.10\,{\rm K\,km\,s^{-1}}$ toward W51M.
Among the 15 positions at which the NO
$F=5/2^{-}\rightarrow3/2^{+}$, SiO 4--3, and H$^{13}$CN 2--1
lines are all detected, their median FWHMs are 3.57, 7.71, and
7.00\,km\,s$^{-1}$, respectively. The NO line is narrower than
the SiO line at 12 of these positions and narrower than the
H$^{13}$CN line at 13 positions. In addition, several SiO and
H$^{13}$CN profiles deviate from a single-Gaussian shape.

\section{Discussion} 
\label{sec:discussion}

 In eight of the nine mapped sources, the spatial distribution of 
the NO  emission differs from those of
SiO 4--3 and H$^{13}$CN 2--1. Depending on the source, these
differences are manifested as spatial offsets between the emission
peaks, differences in the overall morphology, or a larger spatial
extent of the NO emission. In several sources, particularly
G081.71+00.55, G121.30+0.66, and G31.41+0.31, the NO emission
exhibits a clearly larger spatial extent than both SiO 4--3 and
H$^{13}$CN 2--1.
Furthermore, NO is detected at all 17 selected positions, whereas
SiO 4--3 and H$^{13}$CN 2--1 are not detected at two positions
where NO emission is present. These observational results suggest
that the observed NO transition can remain detectable over a wider
range of physical conditions than SiO 4--3 and H$^{13}$CN 2--1.
Extended emission from the same NO
$F=5/2^{-}\rightarrow3/2^{+}$ transition near 150.176\,GHz
was also observed across the Sgr B2 complex by
\citet{2001ApJ...561..244H}. They found that NO was widely
distributed, with a spatial distribution broadly similar to
that of HNO, whereas N$_2$O was concentrated near Sgr B2(N).

Differences in excitation may contribute to the observed
differences in the spatial distributions and detection rates of 
these molecular lines. 
The permanent electric dipole moment of NO is only
approximately 0.16~debye (D) \citep{Byfleet1971}, compared with
approximately 3.10~D for SiO \citep{Raymonda1970}
and approximately 2.98~D for H$^{13}$CN \citep{Nelson1967}.
 However, the
excitation requirements of the particular observed transitions
also depend on their frequencies, level structure, and
collisional rate coefficients. We therefore calculated the optically thin critical
densities at a common reference kinetic temperature of
50 ~K using the Einstein $A$ coefficients and H$_2$
collisional de-excitation rate coefficients from the
Leiden Atomic and Molecular Database
(LAMDA; \citealt{2005A&A...432..369S}). We adopted
$n_{\rm crit}=A_{ul}/\sum_{i<u}\gamma_{ui}$, where the denominator
includes all collisional de-excitation channels from the upper level
to lower-energy levels. The resulting critical densities are
$6.56\times10^3$ and $4.45\times10^3$ cm$^{-3}$ for the NO lines
at 150.17648 and 150.54652 GHz, respectively,
$8.26\times10^5$ cm$^{-3}$ for SiO 4--3, and
$3.99\times10^6$ cm$^{-3}$ for H$^{13}$CN 2--1.
Together with their low upper-level energies
($E_{\rm u}\approx7.2$ K), the lower critical densities of the
observed NO  transitions  may contribute to the larger spatial extent observed in several sources.
Thus, the non-detection of SiO or H$^{13}$CN at
some positions does not necessarily imply that these molecules are
absent. Insufficient excitation may also contribute to their
non-detection.
The more extended distribution of NO therefore likely reflects its less
restrictive excitation requirements together with its widespread
presence throughout the mapped regions, whereas SiO 4--3 and
H$^{13}$CN 2--1 preferentially trace the compact shocked and dense gas
associated with active massive star formation.

In addition to the differences in spatial
distribution, the line profiles provide independent information on
the gas components traced by the three molecules. For consistency
with the spatial analysis, we use the NO
$F=5/2^{-}\rightarrow3/2^{+}$ transition at 150.17648\,GHz for the
following linewidth comparison. Among the 15 positions at which the
NO $F=5/2^{-}\rightarrow3/2^{+}$, SiO 4--3, and
H$^{13}$CN 2--1 lines are all detected, their median FWHMs are
3.57, 7.71, and 7.00\,km\,s$^{-1}$, respectively. The NO line is
narrower than the SiO line at 12 of these 15 positions and narrower
than the H$^{13}$CN line at 13 positions. Thus, although some
individual positions show different behaviour, the NO emission is
generally kinematically narrower than the emission traced by SiO and
H$^{13}$CN.
The broader and frequently non-Gaussian SiO profiles are consistent
with gas affected by shocks, molecular outflows, unresolved velocity
components, or enhanced turbulence. In contrast, the generally
narrower NO profiles suggest that a substantial fraction of the
observed NO emission arises from a less dynamically disturbed gas
component. This kinematic difference complements the spatial result
that the NO emission is frequently offset from the compact SiO
emission and, in several sources, has a larger spatial extent.
Particularly clear examples are found in G081.76+00.59 and
G31.41+0.31. In G081.76+00.59, the NO
$F=5/2^{-}\rightarrow3/2^{+}$ line has an FWHM of
1.70\,km\,s$^{-1}$ at the blue position and
2.85\,km\,s$^{-1}$ at the yellow position, whereas the
corresponding SiO 4--3 linewidths are 6.37 and
14.33\,km\,s$^{-1}$, respectively. Toward the yellow position of
G31.41+0.31, the NO linewidth is 4.07\,km\,s$^{-1}$, compared
with 14.96\,km\,s$^{-1}$ for SiO 4--3. Furthermore, at the blue
position of G31.41+0.31, NO is detected, whereas SiO and
H$^{13}$CN are not detected. These results provide both spatial and
kinematic evidence that a substantial fraction of the NO emission is
not directly associated with the broad shocked-gas component traced
by SiO.

The interpretation of the H$^{13}$CN linewidths
requires additional caution because the $J=2$--1 transition contains
unresolved hyperfine components. Blending among these components can
broaden or distort the observed H$^{13}$CN profiles. Consequently,
the comparison between NO and SiO provides a more direct kinematic
test of the relationship between NO emission and shocked gas, whereas
the H$^{13}$CN profiles provide a qualitative comparison with dense
molecular gas. The observed linewidth trend is consistent with the
single-point survey of \citet{2026A&A...712A.127S}, who found that
NO lines are generally narrower than SiO lines in a larger sample of
massive star-forming regions. Our mapping observations extend this
result by showing that the kinematic differences are accompanied by
spatial offsets between the NO and SiO emission peaks. Together, the
spatial and spectral results suggest that strong shock activity is
unlikely to dominate the observed NO emission on the spatial scales
sampled by the present observations.

From a chemical perspective, gas-phase NO production  mainly
proceeds through the reactions 
$\mathrm{N+OH\rightarrow NO+H}$ and
$\mathrm{NH+O\rightarrow NO+H}$. Both pathways are included in
current astrochemical reaction networks, such as KIDA and UDfA
\citep{wakelam2012kinetic,mcelroy2013umist}.
 Its destruction is dominated by reactions with atomic species, such as $\rm NO + C \rightarrow CN + O$ and $\rm NO + N \rightarrow N_2 + O$, as well as by photoionisation processes \citep{1989ApJ...340..869N,1992A&A...266..463G}.
SiO, on the other hand, is widely recognised as a tracer of shock
activity. In quiescent molecular clouds, most silicon is expected to
be locked within dust grains, primarily in the form of silicate
materials. Shock processing can sputter or disrupt dust grains,
releasing silicon into the gas phase and leading to a substantial
enhancement of the SiO abundance
\citep{1992A&A...254..315M}. Consequently, SiO emission is commonly
associated with molecular outflows and shocked gas, where its
abundance can exceed that in quiescent clouds by more than three
orders of magnitude \citep{97sch}.

The differences among the spatial distributions of the NO
$F=5/2^{-}\rightarrow3/2^{+}$, SiO 4--3, and H$^{13}$CN 2--1
emission therefore indicate that these species trace different
physical and chemical environments within massive star-forming
regions. In particular, the lack of enhanced NO emission toward the
strongest SiO peaks suggests that shock activity is unlikely to be
the dominant factor controlling the observed NO distribution on the
spatial scales probed by our observations. Although shocks may
increase the abundance of OH, a key precursor of NO, they can also
generate ultraviolet radiation capable of efficiently destroying NO
molecules \citep{1989ApJ...340..869N}. These competing chemical
processes may reduce the net enhancement of  NO  associated with
shocks.
Instead, the widespread detection of NO, together with its larger
spatial extent in several sources and its generally narrower line
profiles, suggests that a substantial fraction of the observed NO
emission arises from relatively less dynamically disturbed and
spatially extended molecular gas. Nevertheless, a local contribution
from shock-related chemistry cannot be excluded. Since NO is
chemically linked to both atomic and molecular nitrogen, its spatial
distribution may also provide indirect constraints on nitrogen
cycling within massive star-forming regions. Future
high-angular-resolution observations, combined with detailed chemical
modelling, will be required to further constrain the formation,
destruction, and survival of NO in the interstellar medium.

 \section{Summary and conclusions}
  \label{sec:summary}

Based on OTF mapping observations of NO ($^2\Pi_{1/2}$, $J = 3/2 - 1/2$), SiO 4--3, and H$^{13}$CN 2--1 toward nine massive star-forming regions obtained with the IRAM 30\,m telescope, we compared their spatial distributions  and spectral properties.  The main results are summarised
as follows:

1. In eight of the nine mapped sources, the spatial
distribution of NO differs significantly from those of SiO 4--3
and H$^{13}$CN 2--1. These differences include spatial offsets
between the emission peaks, distinct morphologies, and a larger
spatial extent of the NO emission in several sources.

2.   For eight of the nine mapped sources, two positions were selected,
one at the NO emission peak and the other at the SiO/H$^{13}$CN
emission peak. Only one position was selected toward
W51M, resulting in a total of 17 positions. The two strongest
NO hyperfine transitions, $F=5/2^{-}\rightarrow3/2^{+}$ and
$F=5/2^{+}\rightarrow3/2^{-}$,  were detected toward all 17 positions, whereas SiO 4--3 and H$^{13}$CN 2--1 were detected toward 15 positions. Simultaneous hyperfine-structure fitting of the ten NO components indicates that the observed NO emission is optically thin. 
 
 3. Among the 15 positions at which NO $F=5/2^{-}\rightarrow3/2^{+}$, SiO 4--3, and
H$^{13}$CN 2--1 are all detected, their median FWHMs are 3.57,
7.71, and 7.00~km~s$^{-1}$, respectively. The NO line is narrower
than SiO at 12 of these positions and narrower than H$^{13}$CN at
13 positions. These results indicate that the NO emission is
generally kinematically narrower than the emission traced by SiO and
H$^{13}$CN.

 4. The spatial and kinematic differences suggest that strong shock
activity is unlikely to be the dominant factor controlling the
observed NO emission on the spatial scales probed by our observations.
The widespread detection of NO, its larger spatial extent in several
sources, and its generally narrower line profiles suggest that a
substantial fraction of the observed NO emission is associated with
relatively less dynamically disturbed molecular gas. Nevertheless,
a local contribution from shock-related chemistry cannot be excluded.

Future interferometric observations, combined with detailed chemical
modelling,  will be necessary to further determine the physical environments responsible for the formation, destruction, and survival of NO in the interstellar medium.

\section*{Acknowledgements}
This work is supported by National Key R$\&$D Program of China under grant 2023YFA1608204, the National Natural Science Foundation of China grant 12550003 and the Guangxi Talent Programme (Highland of Innovation Talents). This work is based on observations carried out under project number 151-24, with the IRAM 30m telescope. 

\section*{Data Availability}

The original observational data obtained with the IRAM 30 m telescope are available through the IRAM Science Data Archive. The processed data underlying this article will be shared by the corresponding author, Junzhi Wang (junzhiwang@gxu.edu.cn), upon reasonable request.

\onecolumn
\begin{appendix}

\section{The spatial distribution and spectral lines of all sources}

 \begin{figure}
\begin{center}

% ============================================================
% First group: integrated-intensity maps
% ============================================================

\noindent
\includegraphics[width=0.22\columnwidth]
{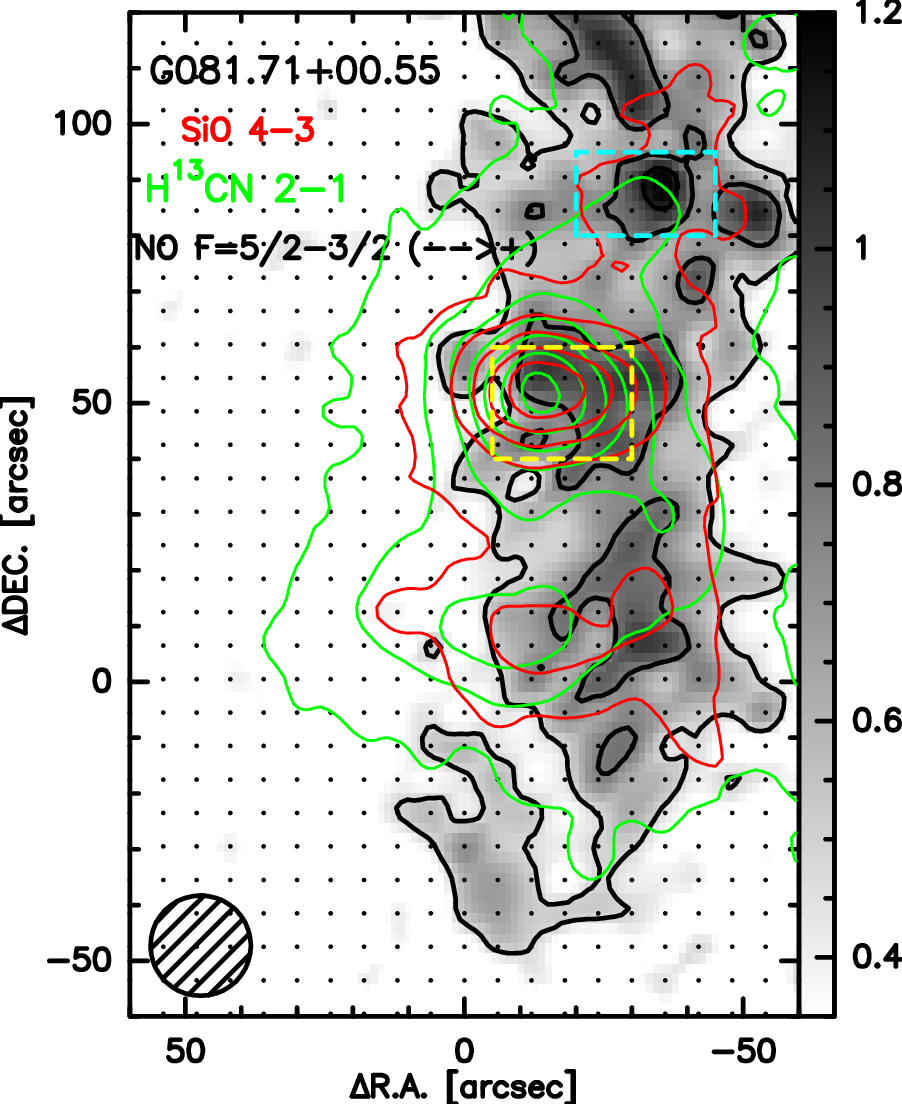}
\hfill
\includegraphics[width=0.22\columnwidth]
{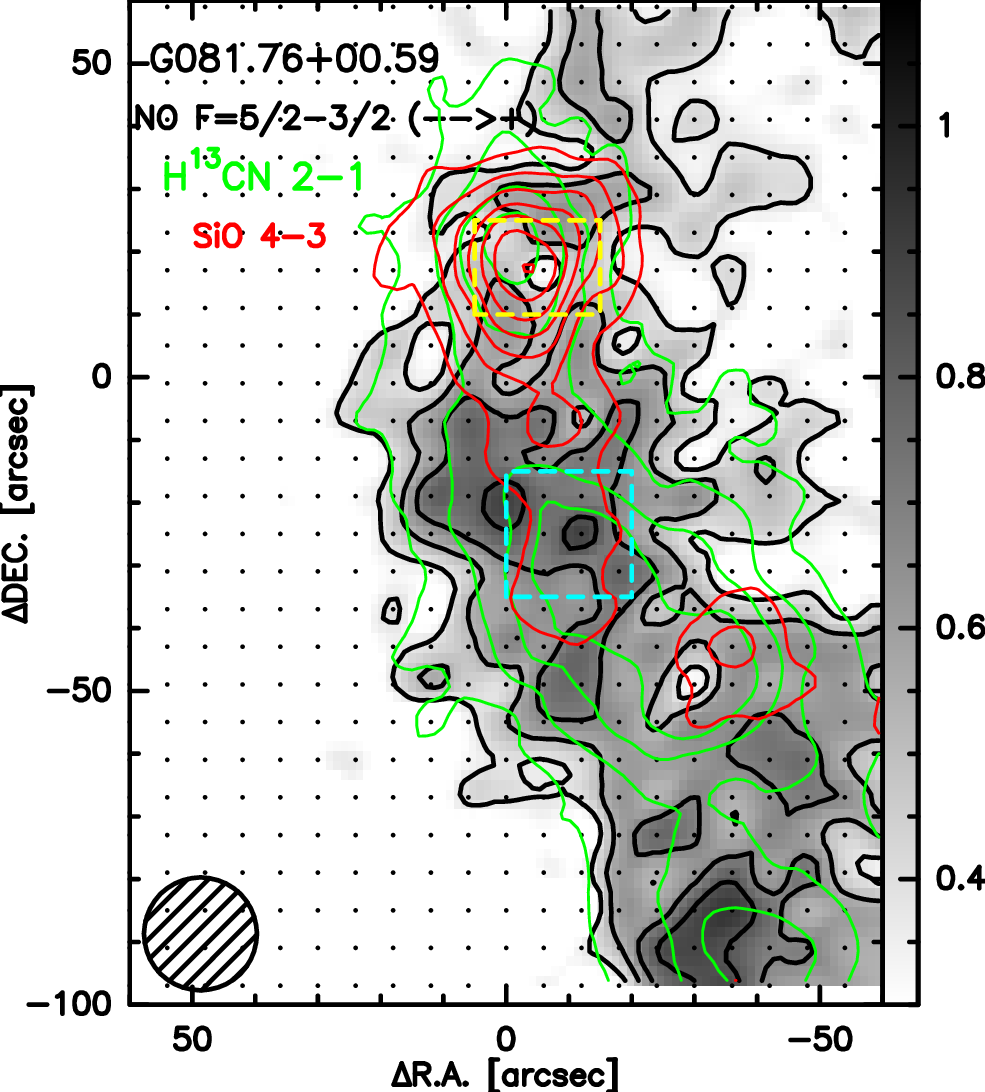}
\hfill
\includegraphics[width=0.22\columnwidth]
{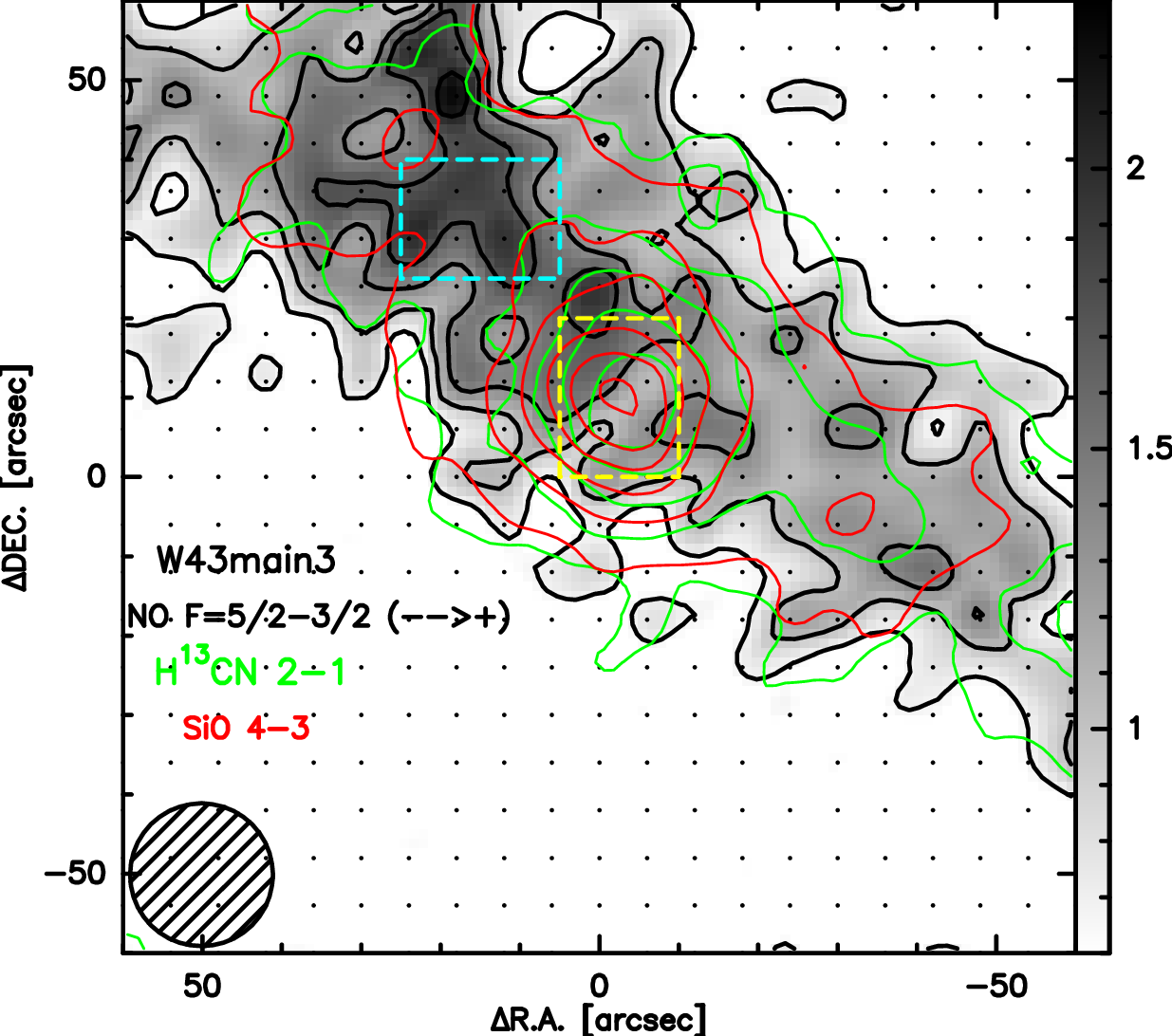}
\hfill
\includegraphics[width=0.22\columnwidth]
{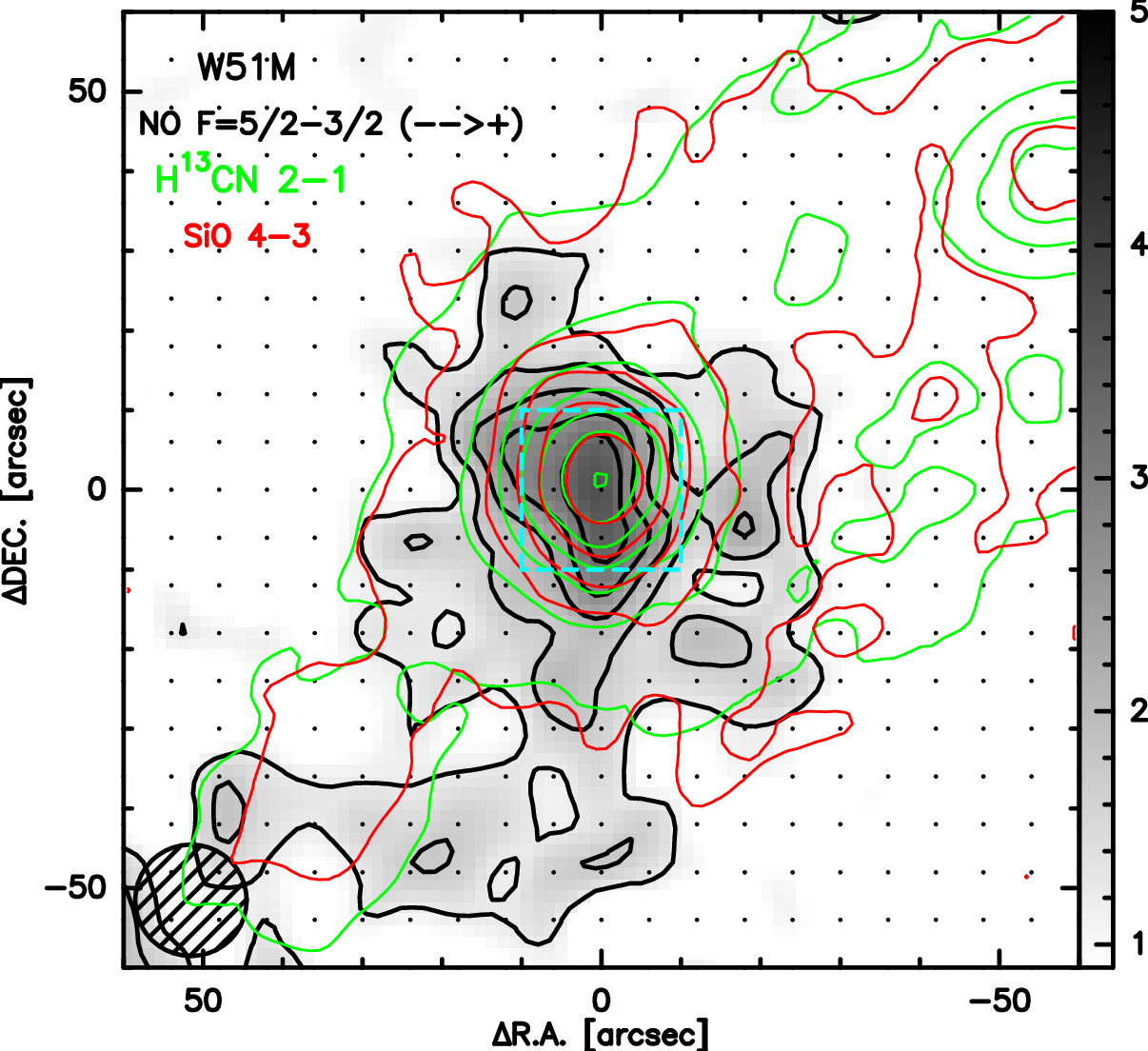}
\par

% ============================================================
% First group: blue-position spectra
% ============================================================

\noindent
\includegraphics[width=0.22\columnwidth]
{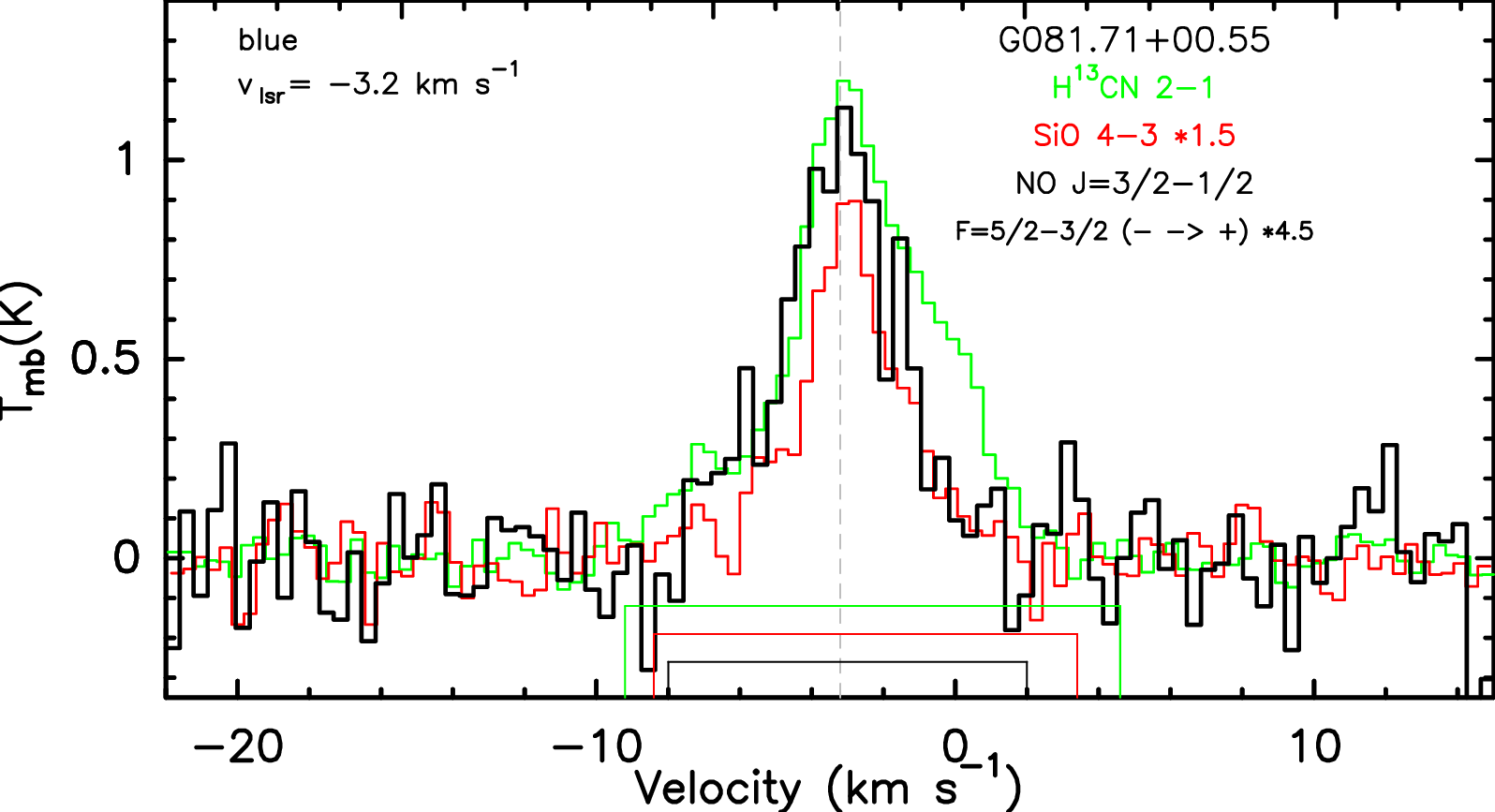}
\hfill
\includegraphics[width=0.22\columnwidth]
{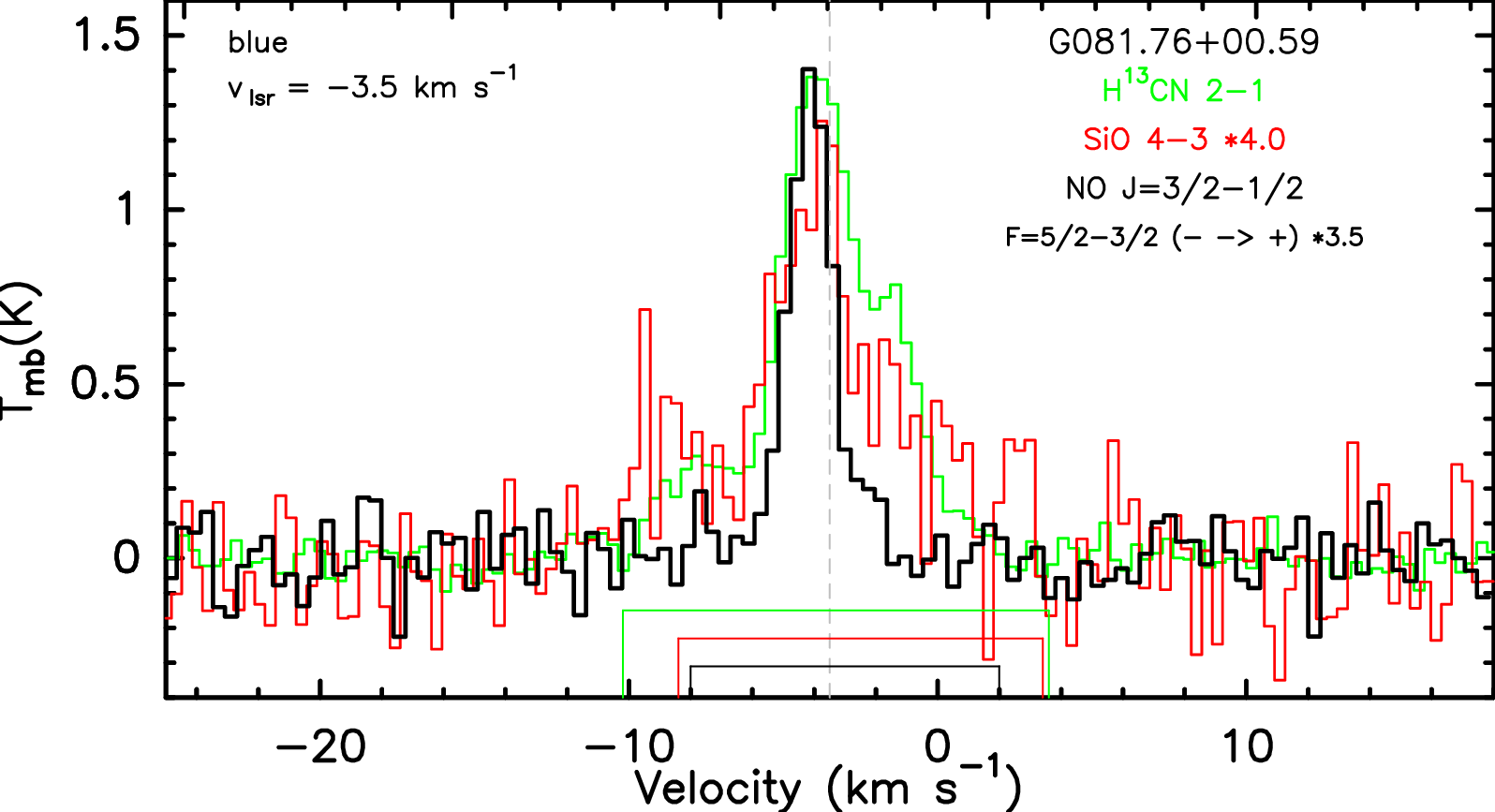}
\hfill
\includegraphics[width=0.22\columnwidth]
{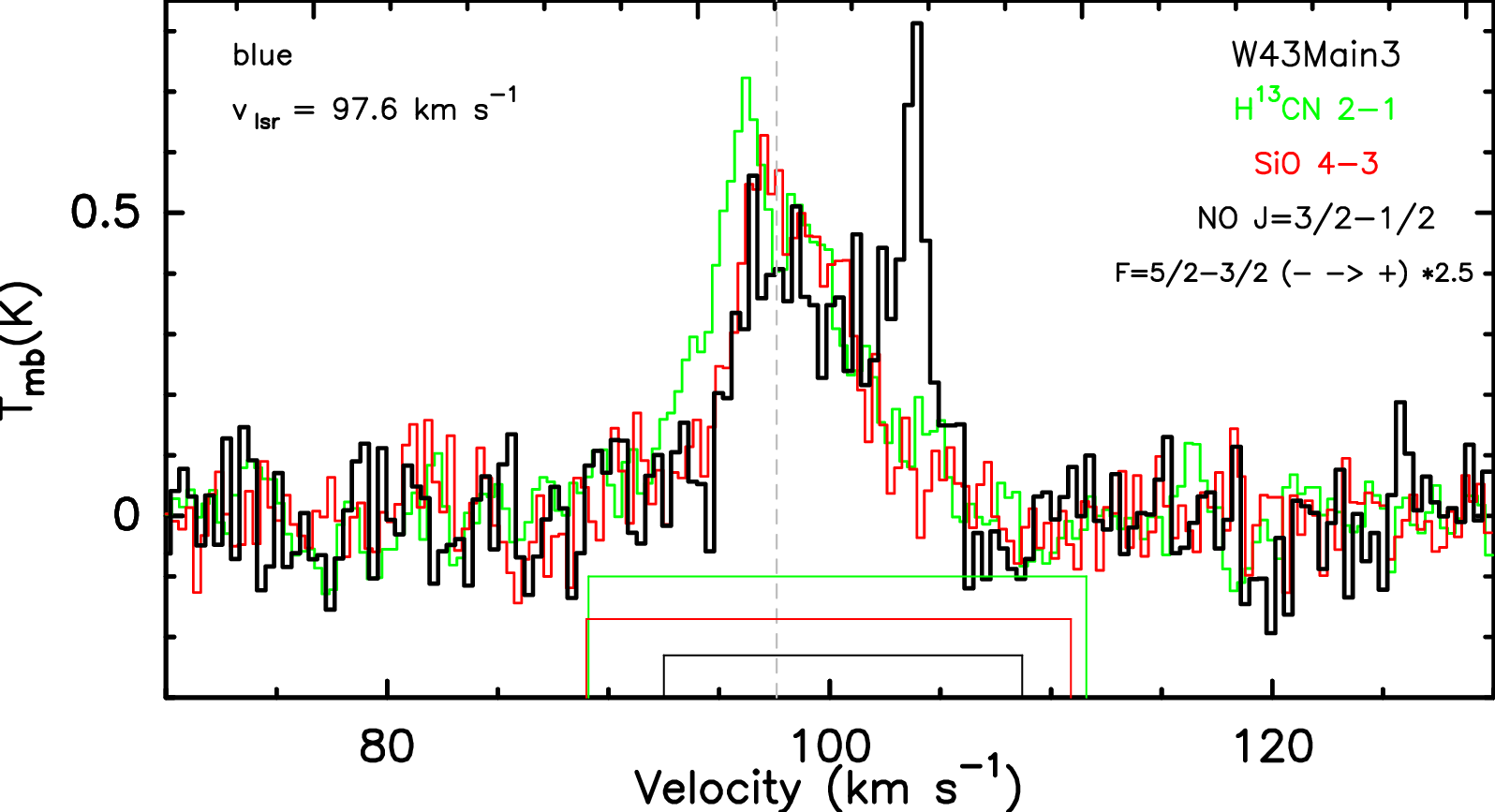}
\hfill
\includegraphics[width=0.22\columnwidth]
{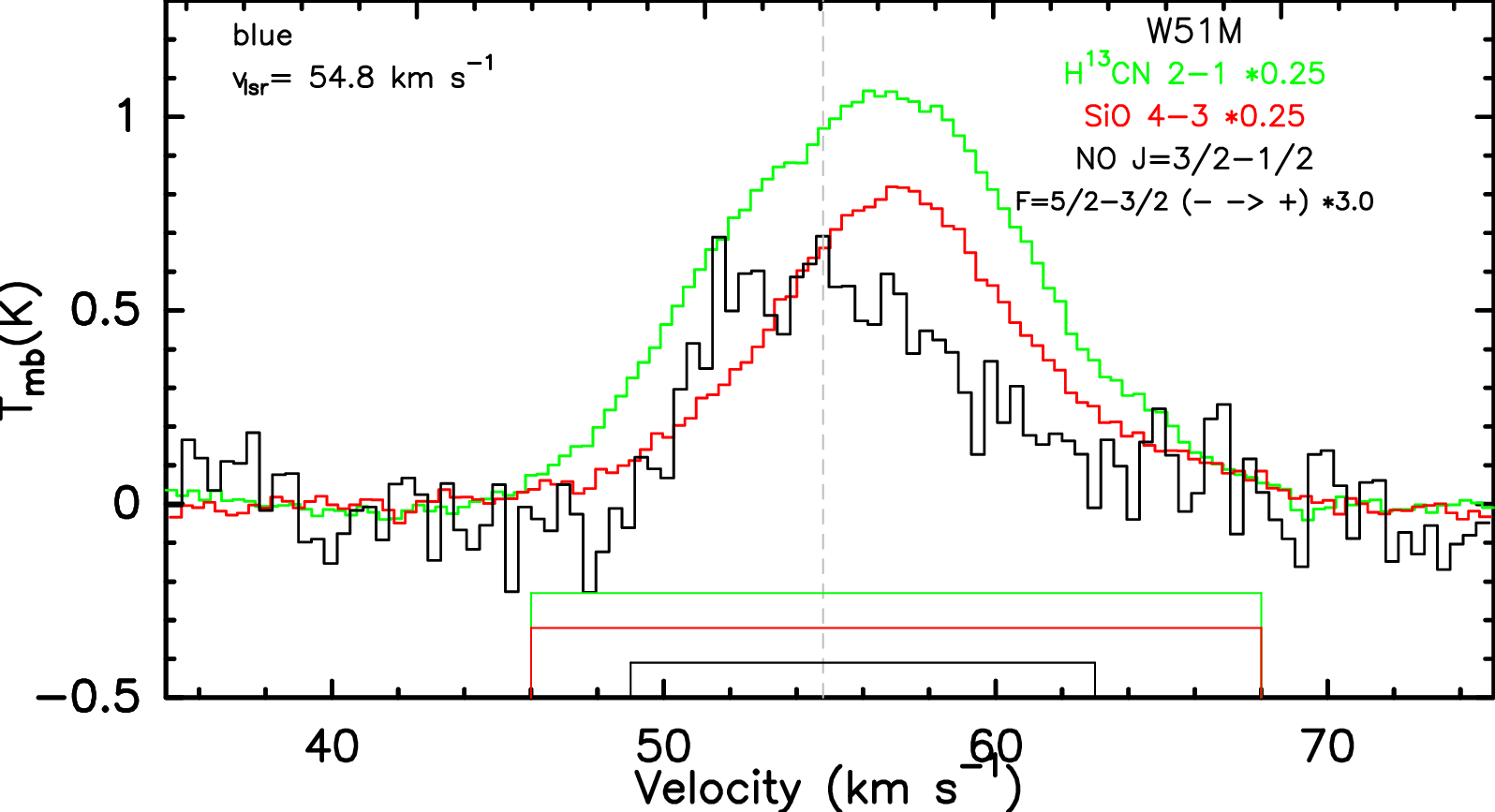}
\par

% ============================================================
% First group: yellow-position spectra
% The fourth position is intentionally left blank.
% ============================================================

\noindent
\includegraphics[width=0.22\columnwidth]
{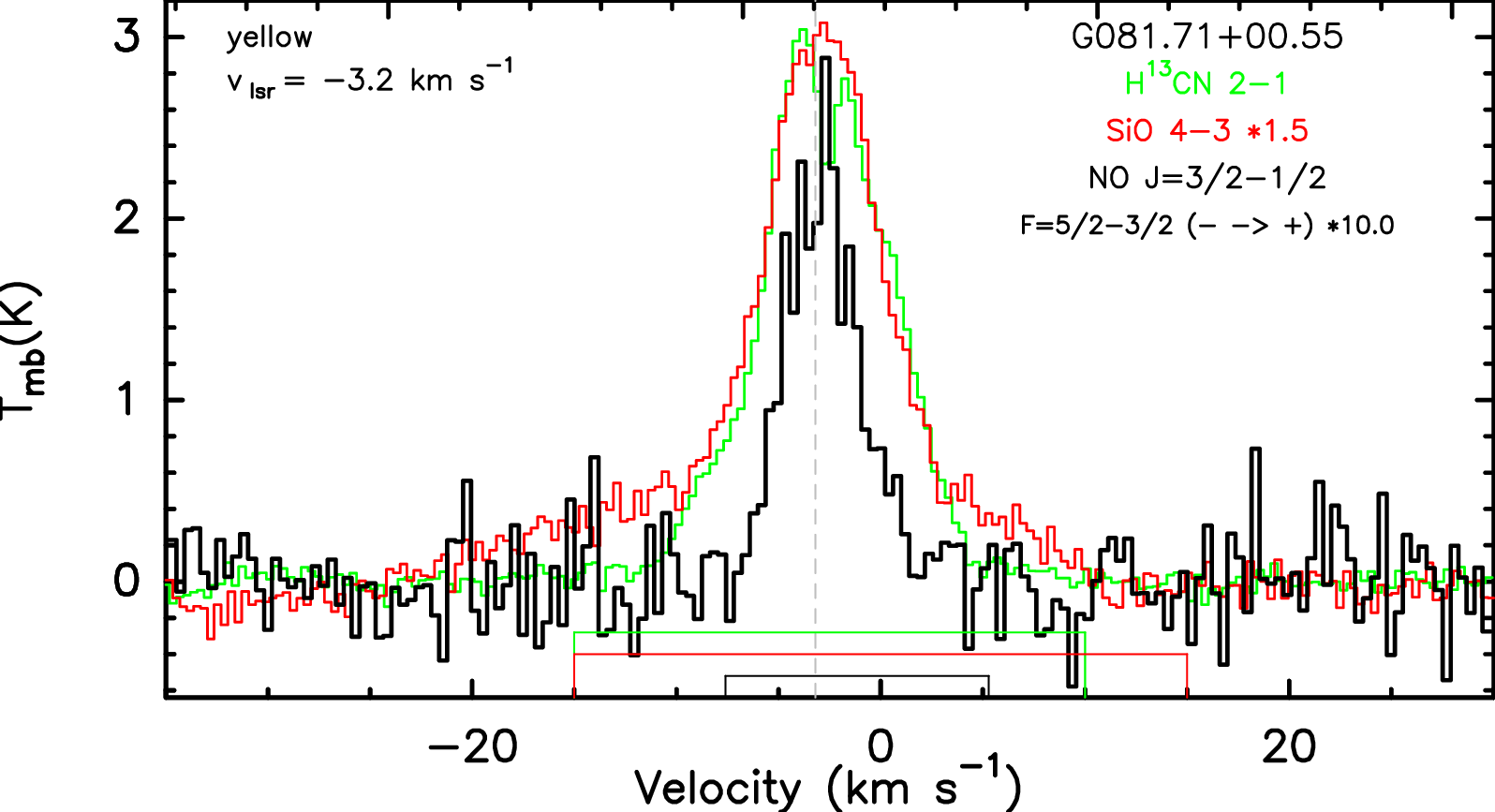}
\hfill
\includegraphics[width=0.22\columnwidth]
{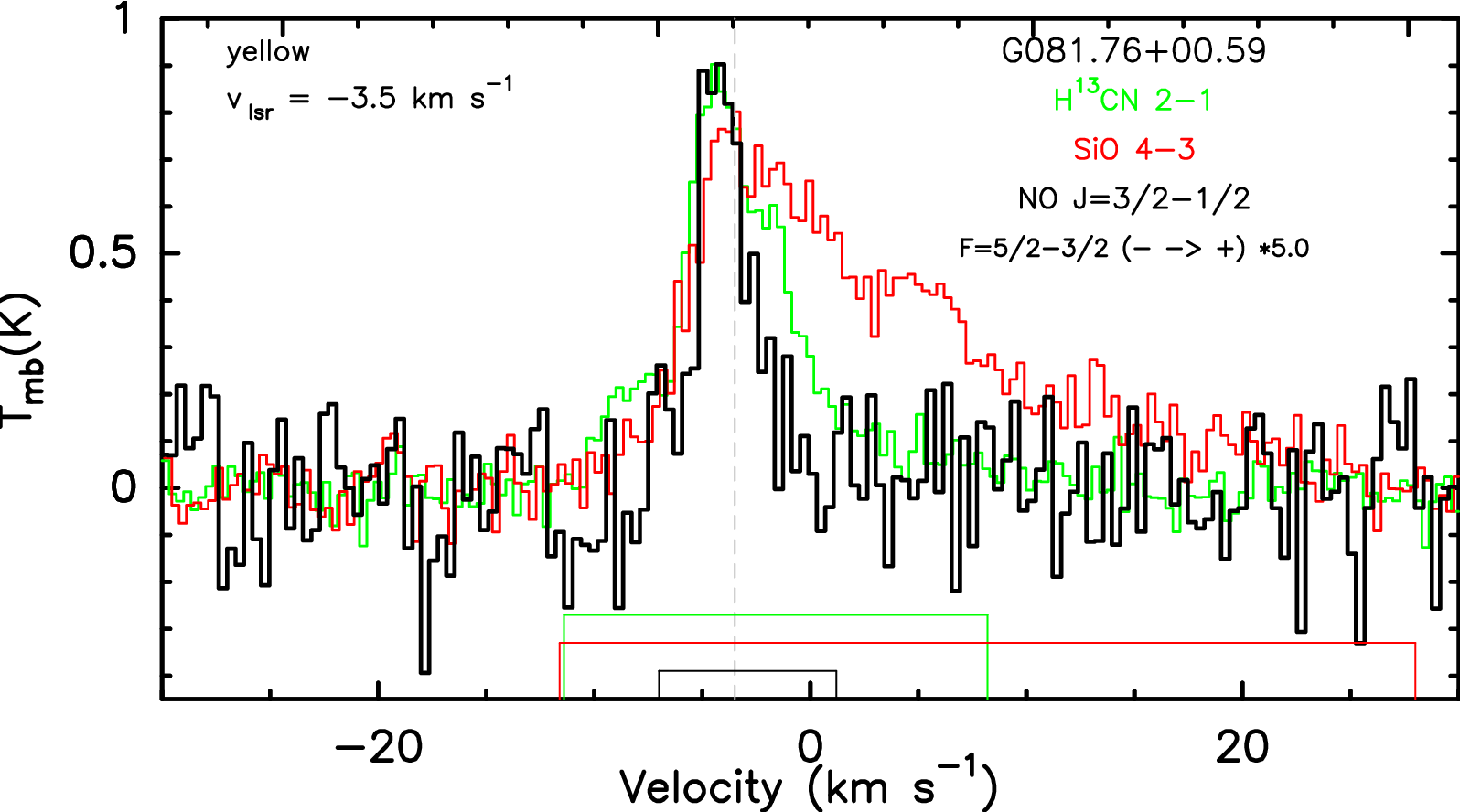}
\hfill
\includegraphics[width=0.22\columnwidth]
{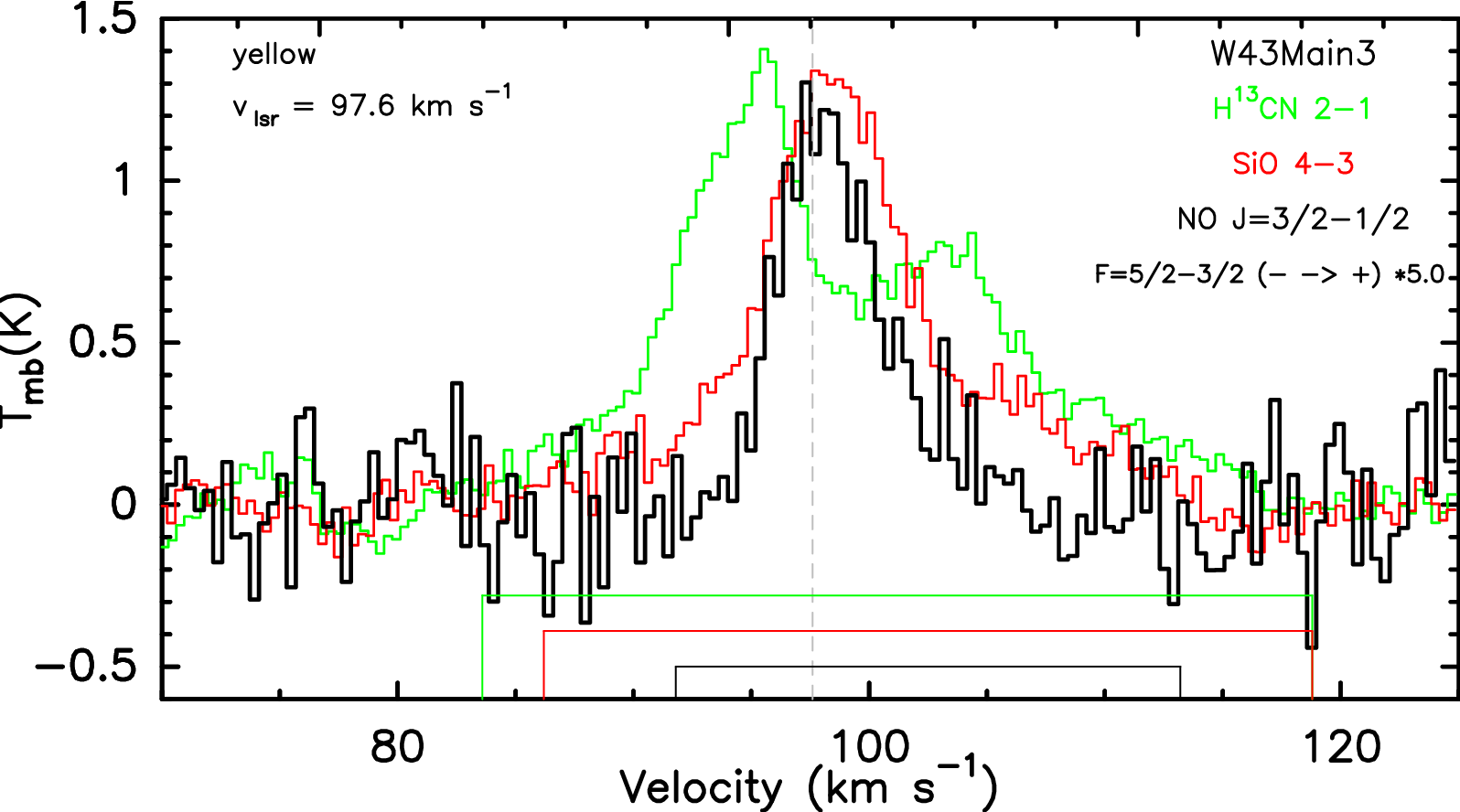}
\hfill
\makebox[0.22\columnwidth]{}
\par

% ============================================================
% Second group: integrated-intensity maps
% ============================================================

\noindent
\includegraphics[width=0.22\columnwidth]
{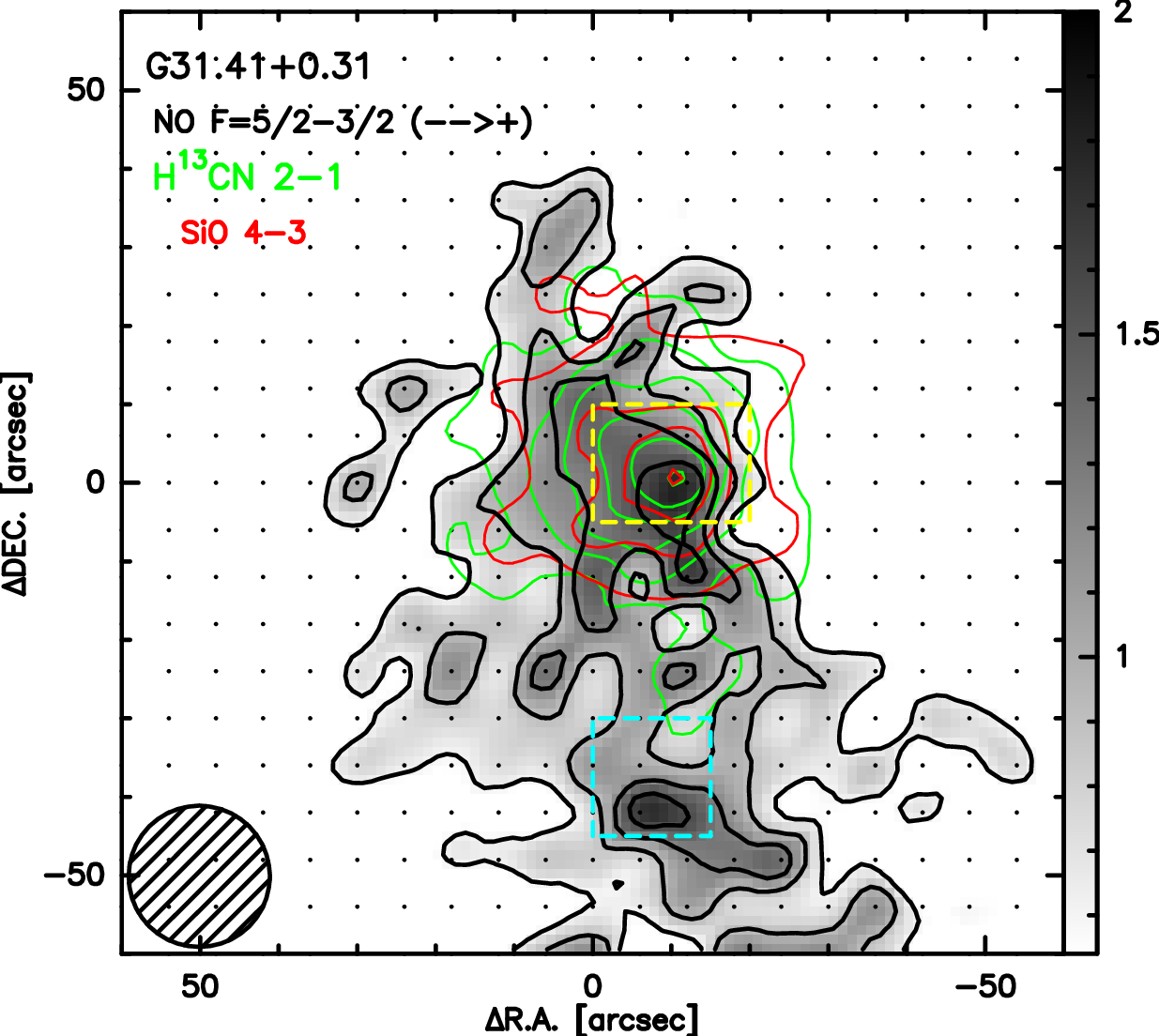}
\hfill
\includegraphics[width=0.22\columnwidth]
{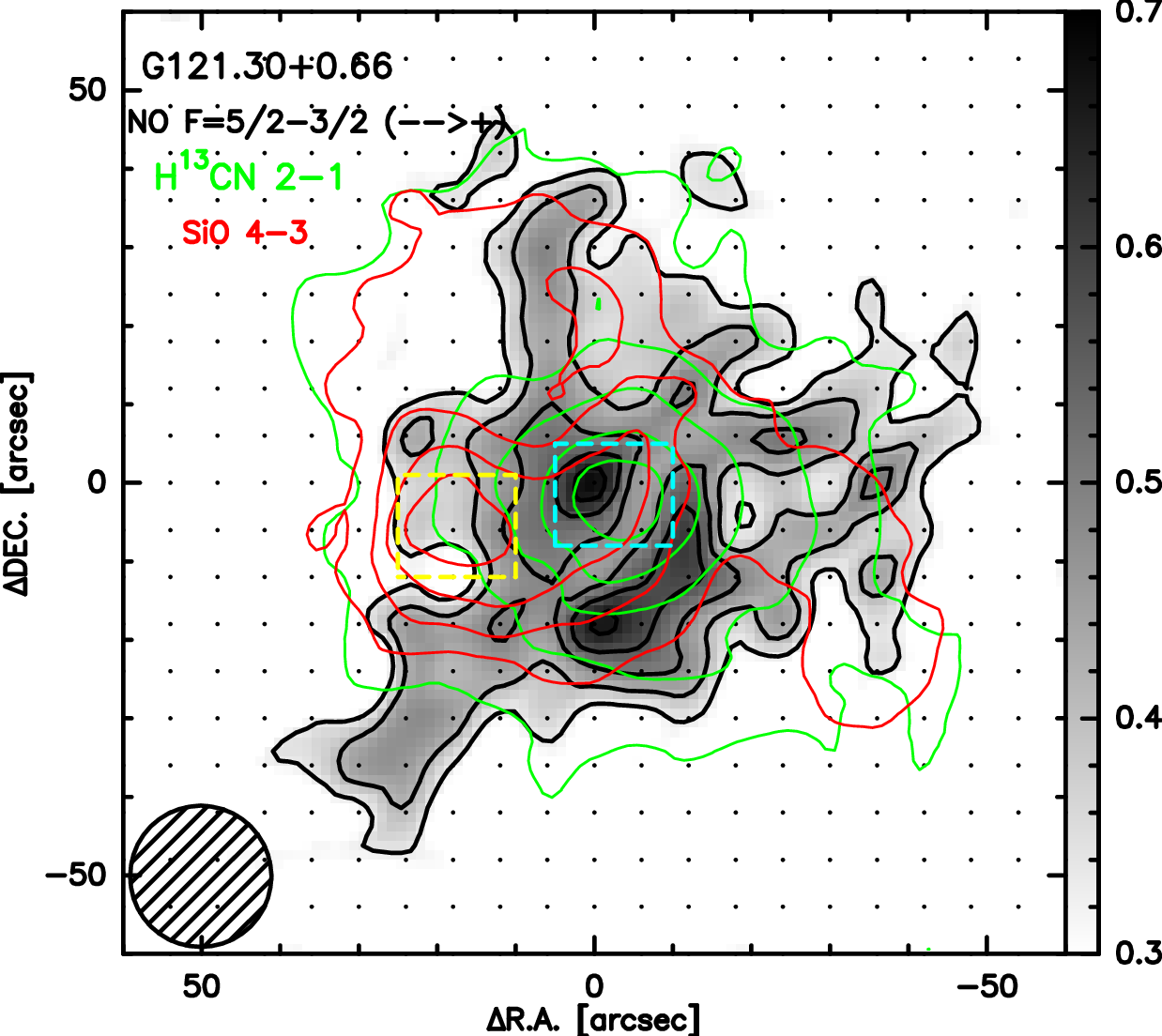}
\hfill
\includegraphics[width=0.22\columnwidth]
{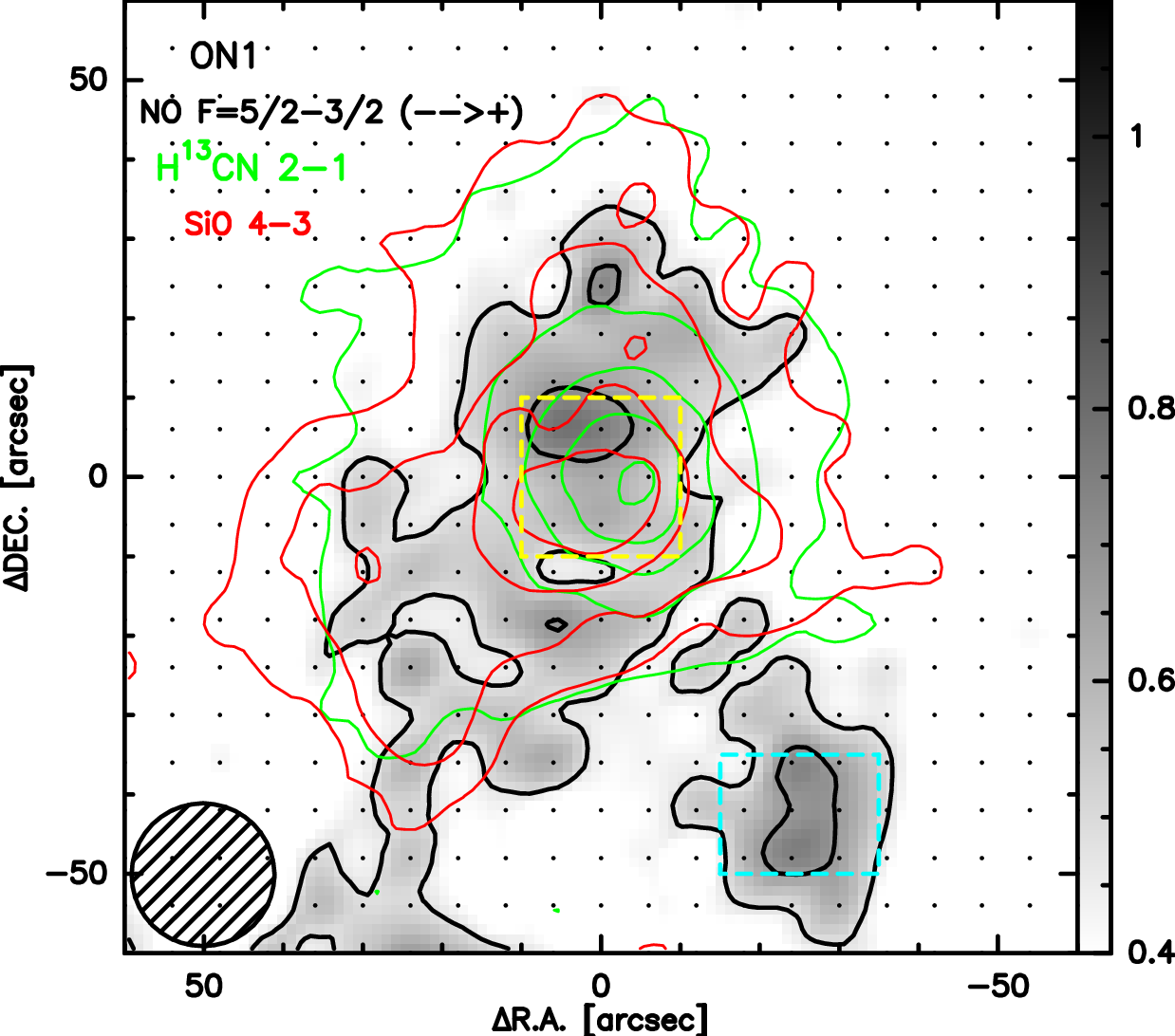}
\hfill
\includegraphics[width=0.22\columnwidth]
{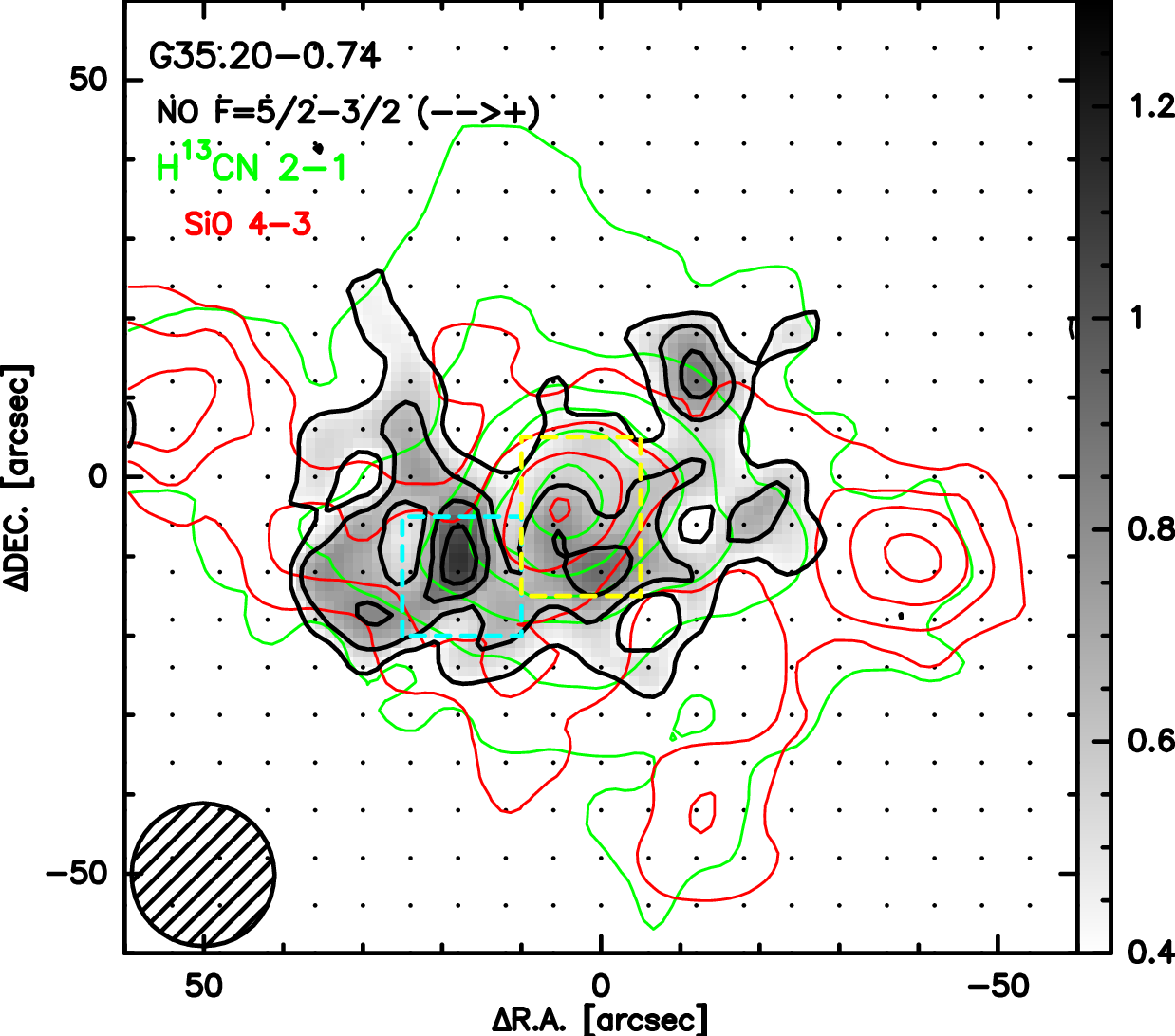}
\par

% ============================================================
% Second group: blue-position spectra
% ============================================================

\noindent
\includegraphics[width=0.22\columnwidth]
{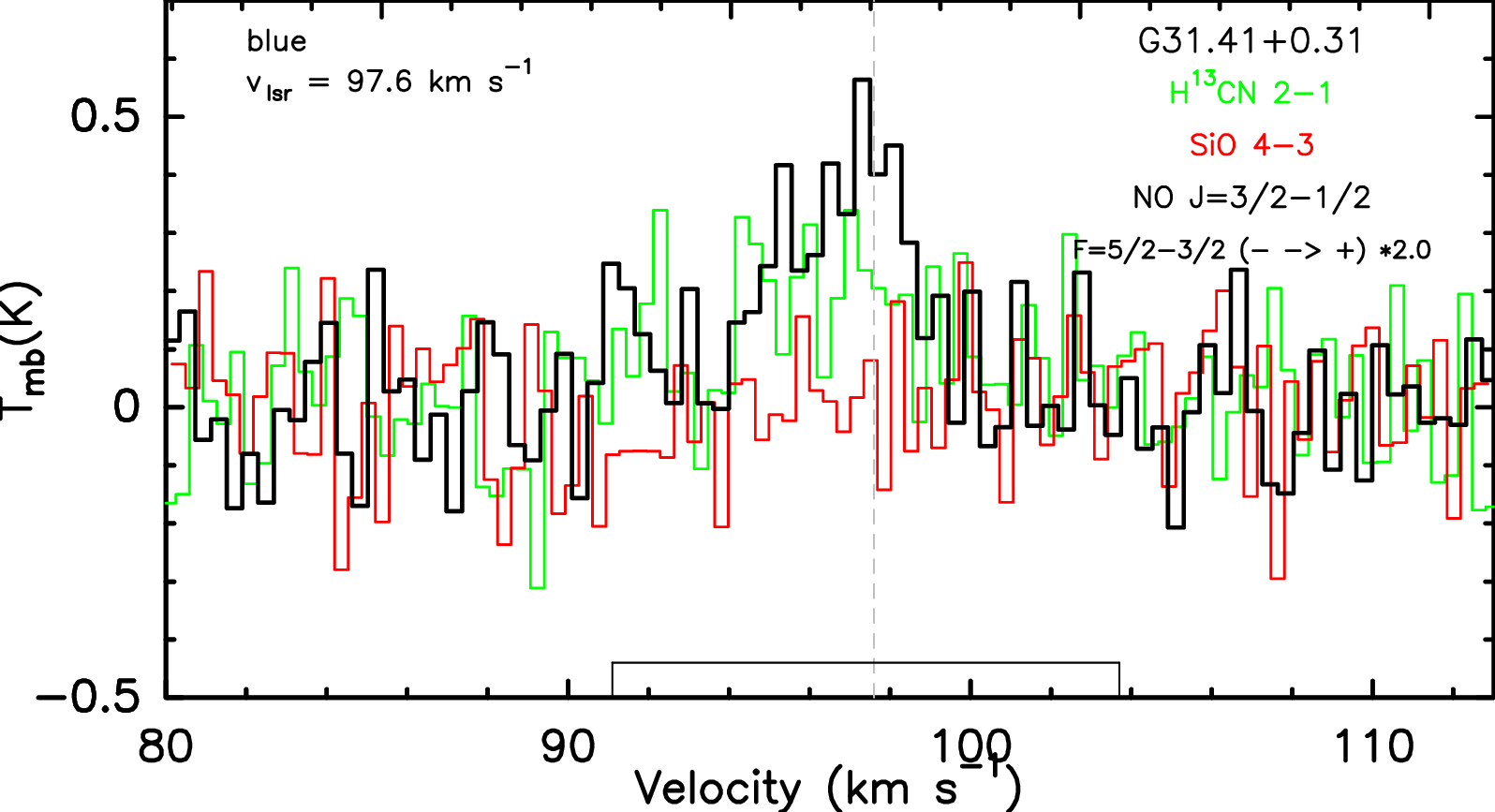}
\hfill
\includegraphics[width=0.22\columnwidth]
{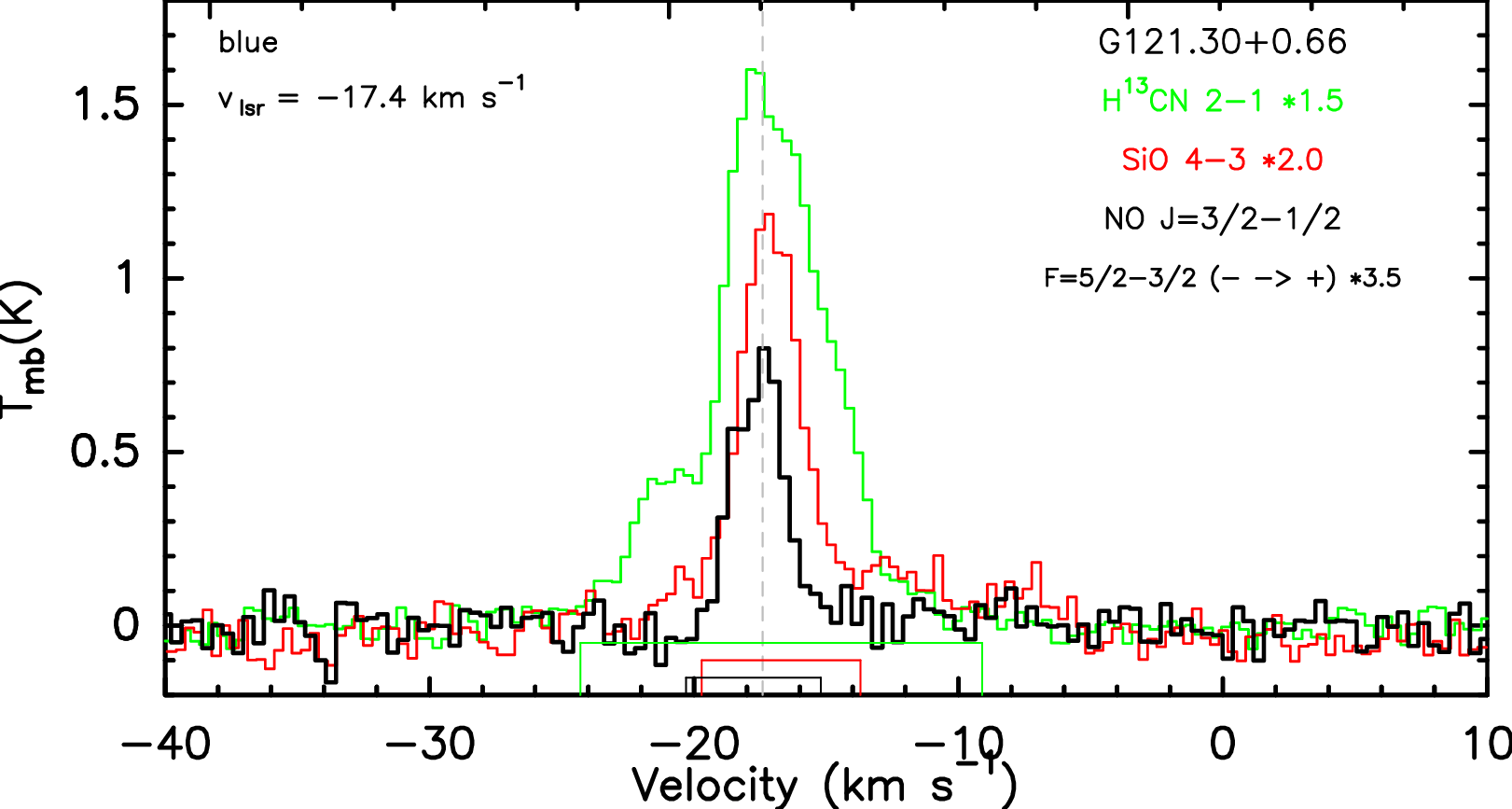}
\hfill
\includegraphics[width=0.22\columnwidth]
{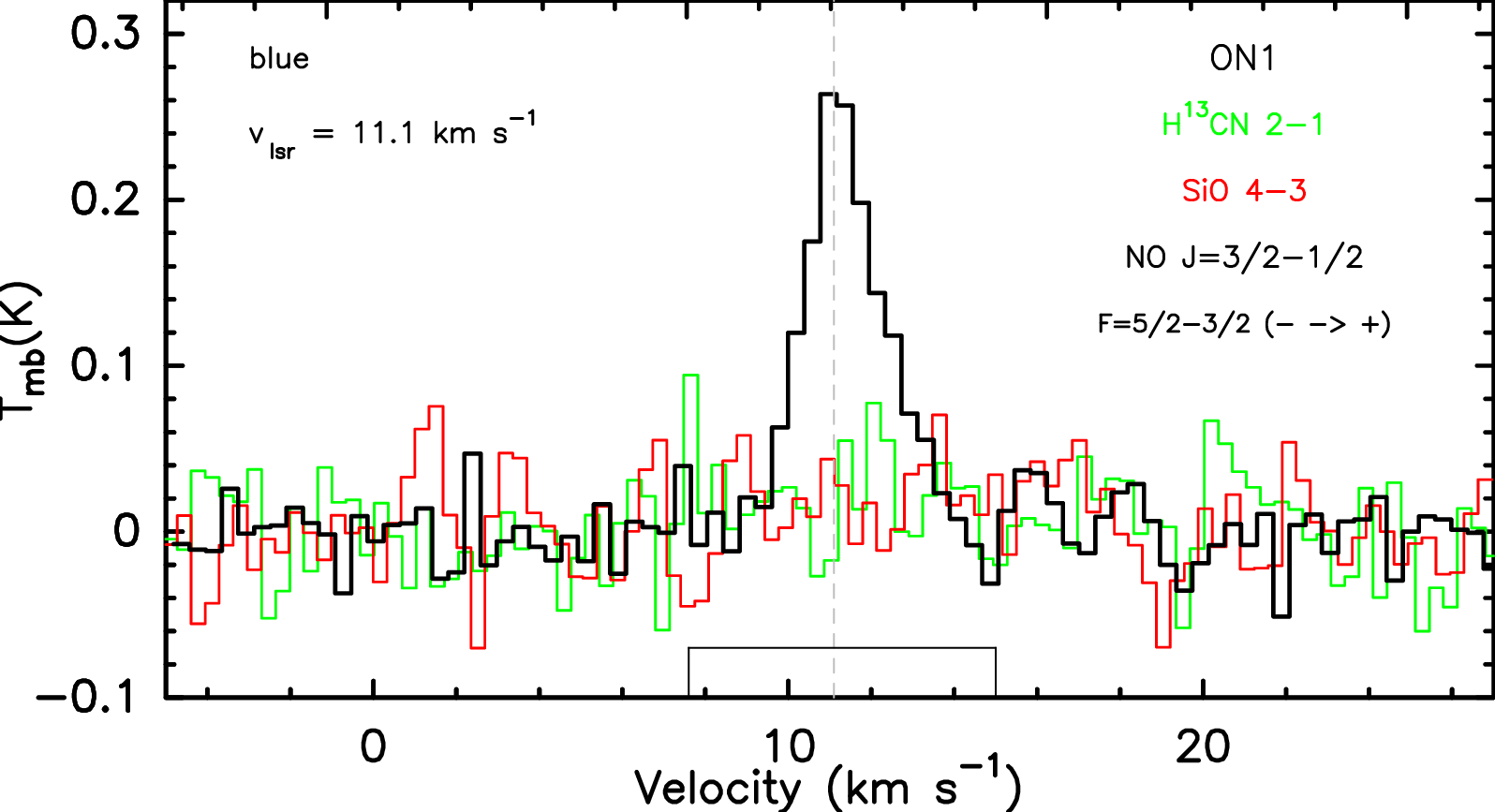}
\hfill
\includegraphics[width=0.22\columnwidth]
{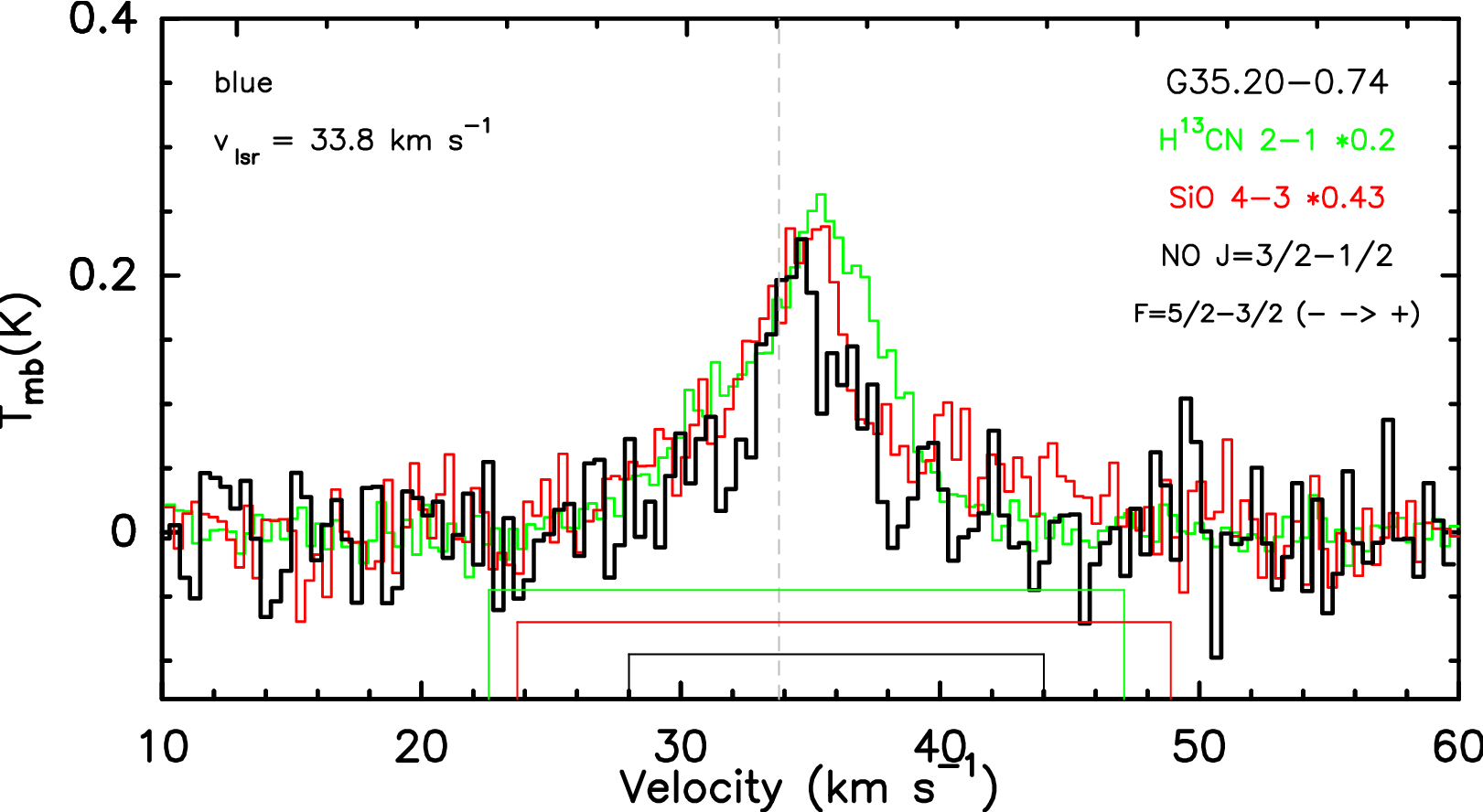}
\par

% ============================================================
% Second group: yellow-position spectra
% ============================================================

\noindent
\includegraphics[width=0.22\columnwidth]
{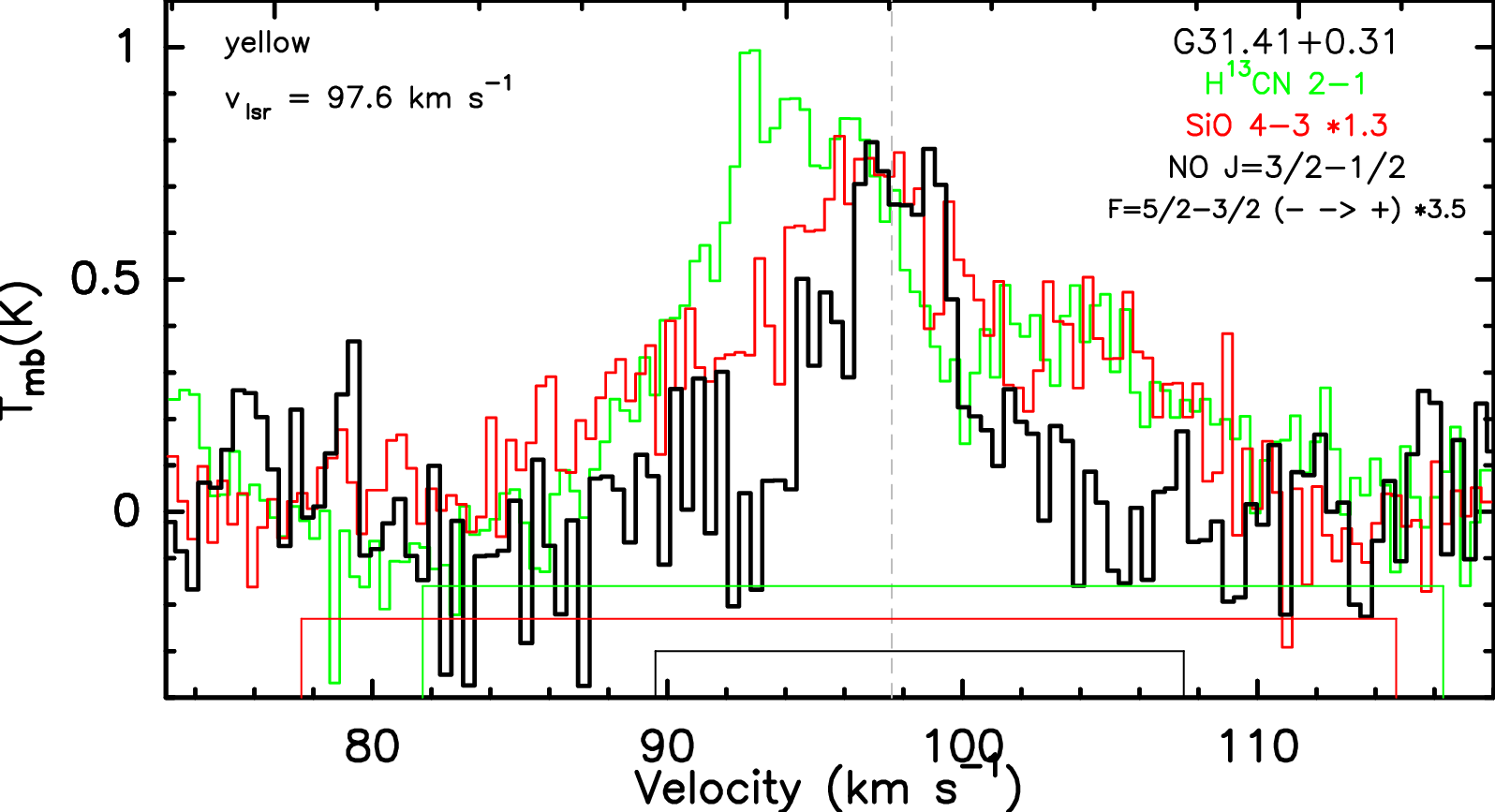}
\hfill
\includegraphics[width=0.22\columnwidth]
{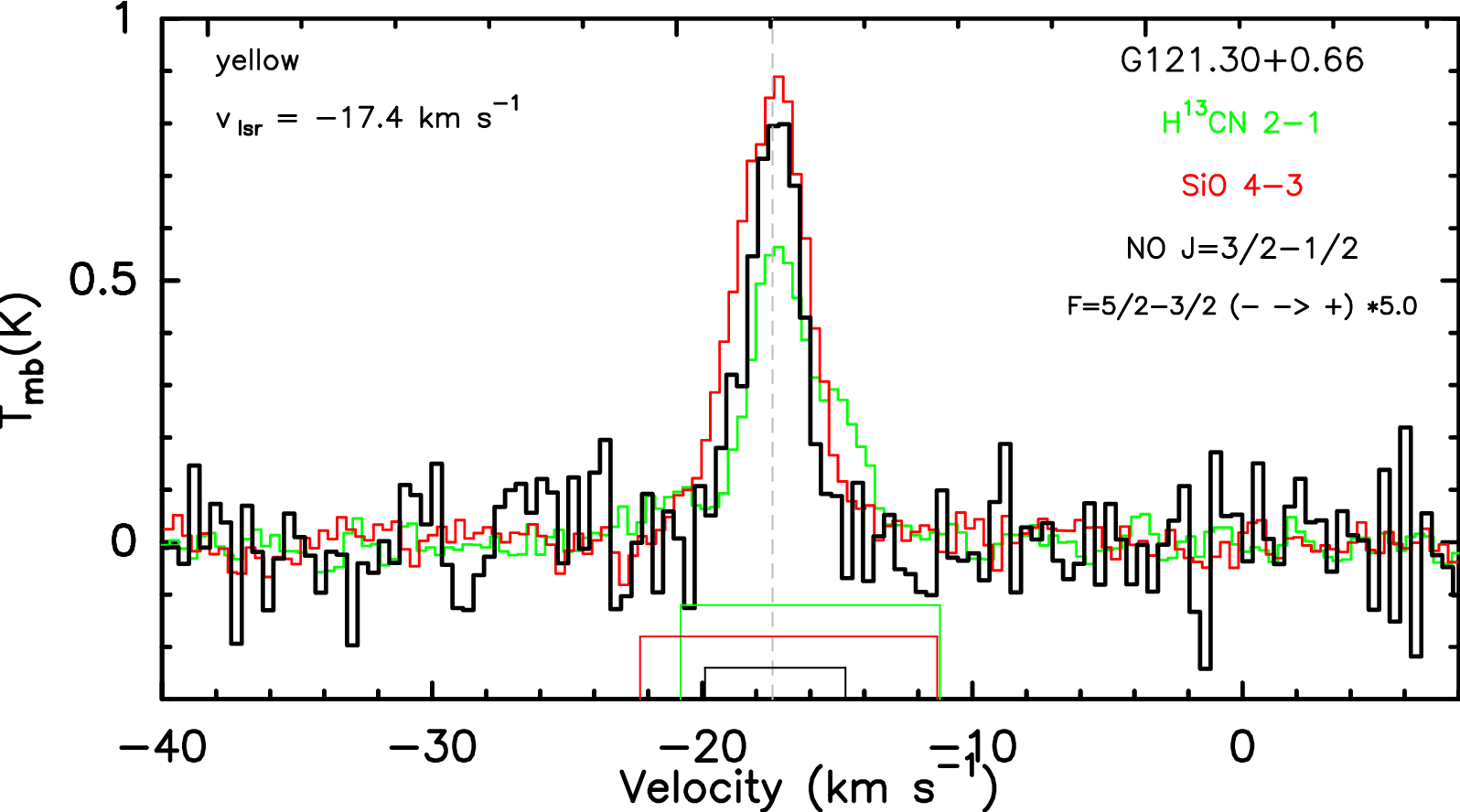}
\hfill
\includegraphics[width=0.22\columnwidth]
{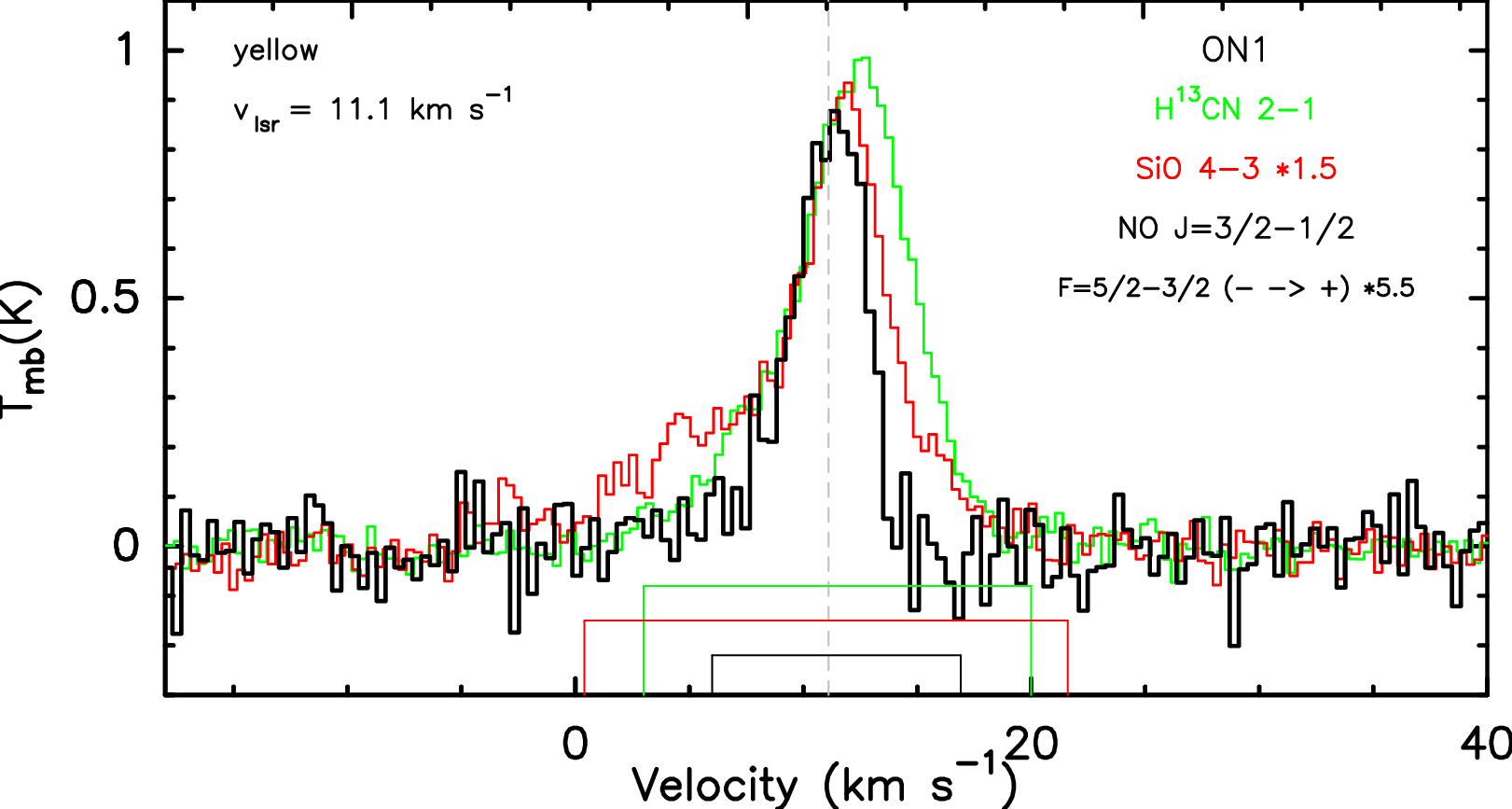}
\hfill
\includegraphics[width=0.22\columnwidth]
{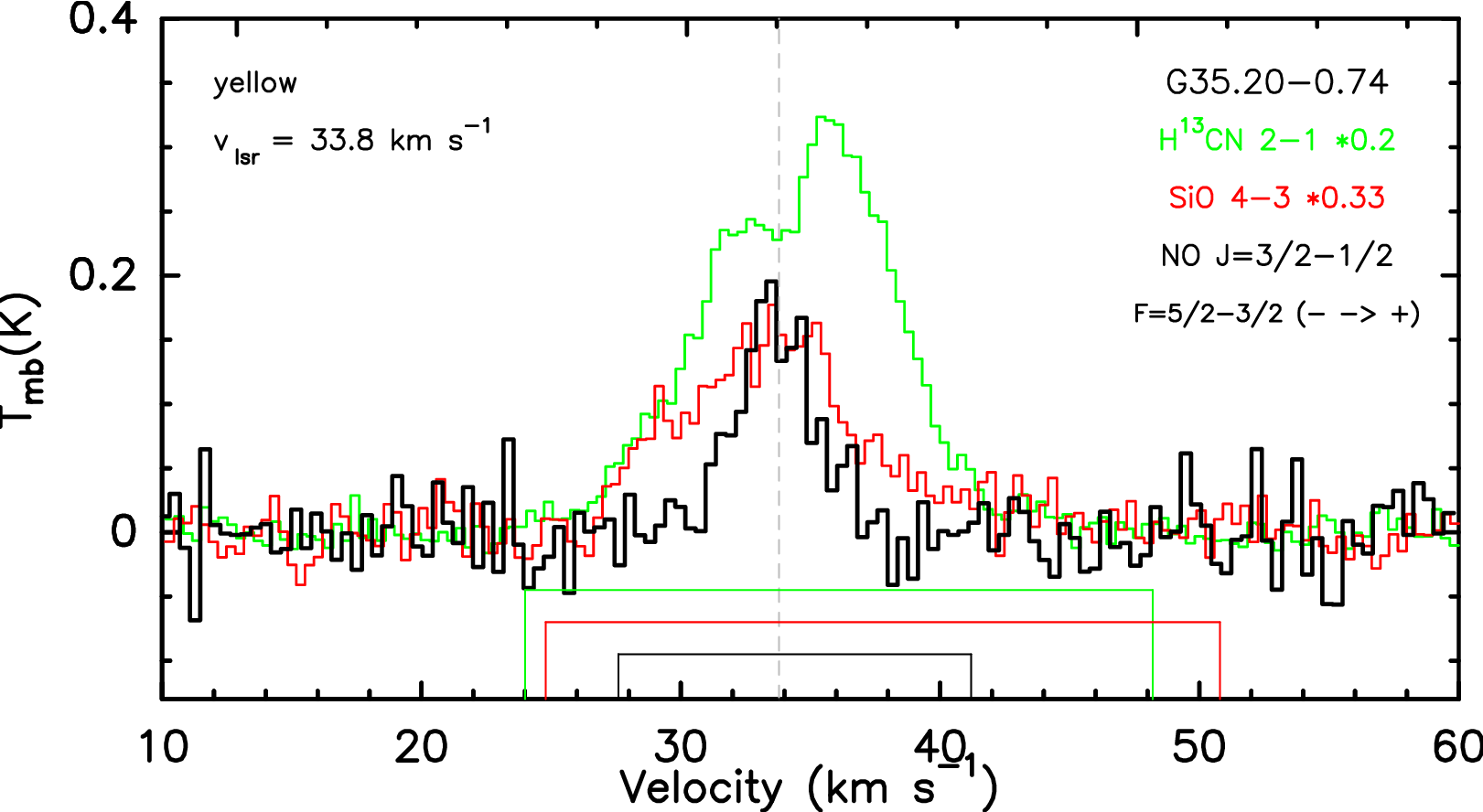}
\par

\caption{Same as Fig.~3 but for the remaining sources.}
\label{Appendix-1}

\end{center}
\end{figure}
\clearpage

\section{Source information and observing parameters in massive star-forming regions}
\label{sec:appendixB}

% 统一设置全局小字体+紧凑间距，适配单页
\renewcommand{\arraystretch}{1} % 缩小行高
\setlength{\floatsep}{5pt plus 1pt minus 1pt}
\setlength{\textfloatsep}{4pt plus 1pt minus 1pt}
\small

% 表格1--3：放在同一页
\begin{table}
\centering
\footnotesize
\renewcommand{\arraystretch}{1.0}

\setlength{\tabcolsep}{4pt}
\caption{Source information and observing parameters in massive star-forming regions.}
\label{table:source2}
\begin{tabular}{ccccccccc}
\hline\hline
Source name & RA & Decl. & rms & Mapping size
            & $v_{\rm LSR}$ & $D$ & Type & Ref. \\
            & (hh:mm:ss) & (dd:mm:ss) & ($10^{-2}$ K) & ($''$)
            & (km\,s$^{-1}$) & (kpc) & & \\
\hline
G081.71+00.55 & 20:39:02.0 & +42:21:58 & 2.4 & 120 $\times$ 180
              & -3.2  & 1.4 & H\,{\sc ii}  & \citep{3} \\
G081.76+00.59 & 20:39:03.0 & +42:25:29 & 2.5 & 120 $\times$ 160
              & -3.5  & 1.4 & Protostar    & \citep{3} \\
G121.30+0.66  & 00:36:47.5 & +63:29:02 & 1.7 & 120 $\times$ 120
              & -17.4 & 1.2 & H\,{\sc ii}  & \citep{1} \\
NGC7538       & 23:13:44.8 & +61:26:50 & 2.9 & 180 $\times$ 120
              & -57.6 & 2.8 & UC H\,{\sc ii} & \citep{1} \\
ON1           & 20:10:09.1 & +31:31:37 & 2.0 & 120 $\times$ 120
              & 11.1  & 6.0 & UC H\,{\sc ii} & \citep{1} \\
W43Main3      & 18:47:47.0 & -01:54:35 & 3.4 & 120 $\times$ 120
              & 97.6  & 6.8 & H\,{\sc ii}  & \citep{1} \\
W51M          & 19:23:43.8 & +14:30:29 & 4.0 & 120 $\times$ 120
              & 54.8  & 5.1 & C H\,{\sc ii} & \citep{1} \\
G31.41+0.31   & 18:47:35.0 & -01:12:46 & 5.6 & 120 $\times$ 120
              & 97.6  & 4.9 & UC H\,{\sc ii} & \citep{1} \\
G35.20-0.74   & 18:58:12.7 & +01:40:36 & 3.8 & 120 $\times$ 120
              & 33.8  & 2.0 & H\,{\sc ii}  & \citep{1} \\
\hline\hline
\end{tabular}

\par\smallskip
\raggedright
\textbf{Notes.}   rms: noise level of the NO spectra;
Mapping size: angular size of the observed map;
$v_{\rm LSR}$: systemic velocity;
$D$: source distance;
Type: source classification.
Ref.: Reference paper for the source distances and classifications

\vspace{1mm}

% 表格2：谱线检测信息
\setlength{\tabcolsep}{13pt}
\centering
\caption{Spectral detection information at the peak  emission positions  of  the NO lines, SiO  4--3, and H$^{13}$CN 2--1.}
\label{table:NO_detection}
\begin{tabular}{ccccc}
\hline\hline
Source name & NO ($F = 5/2$-$3/2(-\rightarrow+,+\rightarrow-)$)  & SiO (4--3) & H$^{13}$CN (2--1) & Colour box \\
\hline
G081.71+00.55 & $\surd$ & $\surd$ & $\surd$ & blue   \\
G081.71+00.55 & $\surd$ & $\surd$ & $\surd$ & yellow \\
G081.76+00.59 & $\surd$ & $\surd$ & $\surd$ & blue   \\
G081.76+00.59 & $\surd$ & $\surd$ & $\surd$ & yellow \\
G121.30+0.66  & $\surd$ & $\surd$ & $\surd$ & blue   \\
G121.30+0.66  & $\surd$ & $\surd$ & $\surd$ & yellow \\
NGC7538       & $\surd$ & $\surd$ & $\surd$ & blue   \\
NGC7538       & $\surd$ & $\surd$ & $\surd$ & yellow \\
ON1           & $\surd$ & ...     & ...     &blue  \\
ON1           & $\surd$ & $\surd$ & $\surd$ & yellow  \\
W43Main3      & $\surd$ & $\surd$ & $\surd$ & blue   \\
W43Main3      & $\surd$ & $\surd$ & $\surd$ & yellow \\
W51M          & $\surd$ & $\surd$ & $\surd$ & blue   \\
G31.41+0.31   & $\surd$ & ...     & ...     & blue \\
G31.41+0.31   & $\surd$ & $\surd$ & $\surd$ & yellow   \\
G35.20-0.74   & $\surd$ & $\surd$ & $\surd$ & blue   \\
G35.20-0.74   & $\surd$ & $\surd$ & $\surd$ & yellow \\
\hline\hline
\end{tabular}

\vspace{1mm}

% 表格3：地图设置参数
\setlength{\tabcolsep}{5pt}
\caption{Information parameters for the map setting of NO, SiO 4--3, and H$^{13}$CN 2--1.}
\label{table:step}
\begin{tabular}{@{}ccccccccccc@{}} % 去除左右边距
\hline\hline
\multirow{3}{*}{Source name} 
& \multicolumn{3}{c}{NO} 
& \multicolumn{3}{c}{SiO (4--3)} 
& \multicolumn{3}{c}{H$^{13}$CN (2--1)} \\
\cmidrule(lr){2-4} \cmidrule(lr){5-7} \cmidrule(l){8-10}
& 1 $\sigma$ & start & step 
& 1 $\sigma$ & start & step 
& 1 $\sigma$ & start & step \\
& (K km/s) & (K km/s) & (K km/s) 
& (K km/s) & (K km/s) & (K km/s) 
& (K km/s) & (K km/s) & (K km/s) \\
\hline
G081.71+00.55 & 0.03 & 0.45 & 0.3  & 0.20 & 1.89 & 4.7  & 0.24 & 1.89 & 4.7  \\
G081.76+00.59 & 0.03 & 0.40 & 0.2  & 0.17 & 1.16 & 1.0  & 0.22 & 1.70 & 1.5  \\
G121.30+0.66  & 0.02 & 0.35 & 0.15 & 0.15 & 0.80 & 0.7  & 0.13 & 0.60 & 1.6  \\
NGC7538       & 0.09 & 0.90 & 0.35 & 0.14 & 1.60 & 3.0  & 0.12 & 1.80 & 3.0  \\
ON1           & 0.06 & 0.50 & 0.2  & 0.13 & 1.00 & 1.35 & 0.10 & 0.90 & 2.4  \\
W43Main3      & 0.03 & 0.70 & 0.35 & 0.26 & 1.62 & 3.4  & 0.23 & 2.43 & 3.7  \\
W51M          & 0.05 & 1.22 & 0.5  & 0.34 & 4.00 & 15.0 & 0.37 & 9.45 & 14.0 \\
G31.41+0.31   & 0.04 & 0.60 & 0.27 & 0.21 & 1.20 & 2.0  & 0.23 & 2.30 & 2.7  \\
G35.20-0.74   & 0.03 & 0.14 & 0.12 & 0.20 & 1.76 & 1.5  & 0.22 & 2.00 & 3.1  \\
\hline\hline
\end{tabular}
\end{table}

\clearpage
\onecolumn % longtable 只能在单栏模式下使用；提前切换，使表4和表5连续排版
\vspace{-3mm}

% 表格4：分布信息（单栏 longtable，避免表4后因 \onecolumn 强制分页）
% 表格4：分布信息
\setlength{\tabcolsep}{4pt}

\begin{longtable}{@{}ccccccc@{}}
\caption{Comparison of the spatial distributions of
NO, SiO 4--3, and H$^{13}$CN 2--1.}
\label{table:distribution_NO}\\

\hline\hline
Source Name
& \multicolumn{3}{c}{Clear feature}
& \multicolumn{3}{c}{Difference in spatial distribution}\\

\cmidrule(lr){2-4}
\cmidrule(lr){5-7}

& NO
& SiO (4--3)
& H$^{13}$CN (2--1)
& NO \& SiO (4--3)
& NO \& H$^{13}$CN (2--1)
& SiO (4--3) \& H$^{13}$CN (2--1)\\

\hline
G081.71+00.55 & $\surd$ & $\surd$ & $\surd$ & $\surd$ & $\surd$ & ...\\
G081.76+00.59 & $\surd$ & $\surd$ & $\surd$ & $\surd$ & $\surd$ & $\surd$\\
G121.30+0.66  & $\surd$ & $\surd$ & $\surd$ & $\surd$ & $\surd$ & ...\\
NGC7538      & $\surd$ & $\surd$ & $\surd$ & $\surd$ & $\surd$ & $\surd$\\
ON1          & $\surd$ & $\surd$ & $\surd$ & ...     & ...     & ...\\
W43Main3     & $\surd$ & $\surd$ & $\surd$ & $\surd$ & $\surd$ & ...\\
W51M         & $\surd$ & $\surd$ & $\surd$ & $\surd$ & $\surd$ & ...\\
G31.41+0.31  & $\surd$ & $\surd$ & $\surd$ & $\surd$ & $\surd$ & ...\\
G35.20-0.74  & $\surd$ & $\surd$ & $\surd$ & $\surd$ & $\surd$ & ...\\
\hline\hline

\end{longtable}

% 表注独立放在表格外，不影响表格列宽
\nopagebreak[4]
{\footnotesize
\noindent
\textit{Notes.} In the ``Clear feature'' columns,
$\surd$ indicates clearly resolved emission structures.
In the ``Difference in spatial distribution'' columns,
$\surd$ indicates a clear difference between the spatial distributions
of the two specified tracers, whereas $\ldots$ indicates no clear
difference at the angular resolution and sensitivity of our observations.
\par
}

% 恢复默认行高
\renewcommand{\arraystretch}{1.0}

\setlength{\tabcolsep}{0.14in}
\begin{longtable}{ccccccl}

\caption{Observed data for the NO, SiO 4--3, and H$^{13}$CN 2--1 lines.}
\label{table:Observed date_NO}\\
\hline
 \hline
\multicolumn{1}{l}{Source name} & \multicolumn{2}{c}{Molecular line} & \multicolumn{1}{c}{$\int T_{\rm mb}\rm  d\rm{v}$} & \multicolumn{1}{c}{FWHM} & $T_{\rm peak}$  & Box colour \\

\multicolumn{1}{l}{  } & \multicolumn{2}{c}{ } & \multicolumn{1}{c}{(K·km\,s$^{-1}$)} & \multicolumn{1}{c}{ (km\,s$^{-1}$) } &  (K)   &  \\

\hline
\endfirsthead
\caption{Continued (NO/SiO/H$^{13}$CN lines).}\\
\hline
\hline
\multicolumn{1}{l}{Source name} & \multicolumn{2}{c}{Molecular Line} & \multicolumn{1}{c}{$\int T_{\rm mb}\rm  d\rm{v}$} & \multicolumn{1}{c}{FWHM} & $T_{\rm peak}$  & Box colour \\
\multicolumn{1}{l}{  } & \multicolumn{2}{c}{ } & \multicolumn{1}{c}{(K·km\,s$^{-1}$)} & \multicolumn{1}{c}{ (km\,s$^{-1}$) } &  (K)   &  \\
\hline
\endhead
\hline   
\endfoot
% -------------------- G081.71+00.55 --------------------
G081.71+00.55  & NO  & $F=5/2^{-}\rightarrow3/2^{+}$  & $1.04 \pm 0.05$ & $4.25 \pm 0.23$ & 0.23 & blue \\
        & NO  & $F=5/2^{+}\rightarrow3/2^{-}$  & $0.98 \pm 0.07$ & $4.22 \pm 0.38$ & 0.22 &  \\
        & SiO     & 4--3 & $1.83 \pm 0.08$ & $3.29 \pm 0.18$ & 0.52 &  \\
        & H$^{13}$CN & 2--1 & $^{a}$$5.55 \pm 0.08$ & $4.99 \pm 0.09$ & 1.05 &  \\
G081.71+00.55  & NO  & $F=5/2^{-}\rightarrow3/2^{+}$  & $0.91 \pm 0.06$ & $3.83 \pm 0.29$ & 0.22 & yellow \\
        & NO  & $F=5/2^{+}\rightarrow3/2^{-}$  & $0.88 \pm 0.05$ & $3.66 \pm 0.28$ & 0.23 &  \\
        & SiO     & 4--3 & $^{a}$$15.85 \pm 0.28$ & $7.71 \pm 0.18$ & 1.93 &  \\
        & H$^{13}$CN & 2--1 & $^{a}$$22.44 \pm 0.12$ & $7.48 \pm 0.05$ & 2.82 &  \\
% -------------------- G081.76+00.59 --------------------
G081.76+00.59	& NO  & $F=5/2^{-}\rightarrow3/2^{+}$  & $0.71 \pm 0.03$ & $1.70 \pm 0.09$ & 0.39 & blue \\
        & NO  & $F=5/2^{+}\rightarrow3/2^{-}$  & $0.75 \pm 0.03$ & $1.86 \pm 0.10$ & 0.38 &  \\
        & SiO     & 4--3 & $^{a}$$1.39 \pm 0.10$ & $6.37 \pm 0.65$ & 0.21 &  \\
        & H$^{13}$CN & 2--1 & $^{a}$$5.80 \pm 0.08$ & $4.47 \pm 0.08$ & 1.22 &  \\
G081.76+00.59	& NO  & $F=5/2^{-}\rightarrow3/2^{+}$  & $0.48 \pm 0.04$ & $2.85 \pm 0.32$ & 0.17 & yellow \\
        & NO  & $F=5/2^{+}\rightarrow3/2^{-}$  & $0.47 \pm 0.04$ & $2.82 \pm 0.28$ & 0.16 &  \\
        & SiO     & 4--3 & $^{a}$$9.41 \pm 0.25$ & $14.33 \pm 0.49$ & 0.62 &  \\
        & H$^{13}$CN & 2--1 & $^{a}$$4.96 \pm 0.10$ & $6.17 \pm 0.17$ & 0.76 &  \\
% -------------------- G121.30+0.66 --------------------
G121.30+0.66 & NO & $F=5/2^{-}\rightarrow3/2^{+}$ & $0.52 \pm 0.02$ & $2.23 \pm 0.09$ & 0.22 & blue \\
        & NO & $F=5/2^{+}\rightarrow3/2^{-}$ & $0.54 \pm 0.02$ & $2.36 \pm 0.10$ & 0.21 & \\
        & SiO & 4--3 & $^{a}$$1.41 \pm 0.04$ & $2.45 \pm 0.08$ & 0.54 & \\
        & H$^{13}$CN & 2--1 & $^{a}$$5.28 \pm 0.04$ & $5.05 \pm 0.05$ & 0.98 & \\

G121.30+0.66 & NO & $F=5/2^{-}\rightarrow3/2^{+}$ & $0.40 \pm 0.03$ & $2.31 \pm 0.18$ & 0.16 & yellow \\
        & NO & $F=5/2^{+}\rightarrow3/2^{-}$ & $0.34 \pm 0.02$ & $2.05 \pm 0.13$ & 0.16 & \\
        & SiO & 4--3 & $^{a}$$2.94 \pm 0.05$ & $3.21 \pm 0.06$ & 0.86 & \\
        & H$^{13}$CN & 2--1 & $^{a}$$1.97 \pm 0.05$ & $3.74 \pm 0.12$ & 0.50 & \\
% -------------------- NGC7538 --------------------
NGC7538	& NO  & $F=5/2^{-}\rightarrow3/2^{+}$  & $1.92 \pm 0.04$ & $2.66 \pm 0.06$ & 0.63 & blue \\
        & NO  & $F=5/2^{+}\rightarrow3/2^{-}$  & $1.95 \pm 0.04$ & $2.90 \pm 0.07$ & 0.63 &  \\
        & SiO     & 4--3 & $^{a}$$2.57 \pm 0.09$ & $6.66 \pm 0.30$ & 0.36 &  \\
        & H$^{13}$CN & 2--1 & $^{a}$$3.90 \pm 0.08$ & $6.21 \pm 0.15$ & 0.59 &  \\
NGC7538	& NO  & $F=5/2^{-}\rightarrow3/2^{+}$  & $0.95 \pm 0.05$ & $5.17 \pm 0.32$ & 0.17 & yellow \\
        & NO  & $F=5/2^{+}\rightarrow3/2^{-}$  & $1.11 \pm 0.06$ & $5.71 \pm 0.36$ & 0.18 &  \\
        & SiO     & 4--3 & $^{a}$$10.01 \pm 0.16$ & $8.18 \pm 0.17$ & 1.15 &  \\
        & H$^{13}$CN & 2--1 & $^{a}$$11.87 \pm 0.09$ & $7.00 \pm 0.06$ & 1.59 &  \\
% -------------------- ON1 --------------------
ON1	& NO  & $F=5/2^{-}\rightarrow3/2^{+}$  & $0.62 \pm 0.02$ & $3.67 \pm 0.15$ & 0.16 & blue \\
        & NO  & $F=5/2^{+}\rightarrow3/2^{-}$  & $0.71 \pm 0.03$ & $4.34 \pm 0.20$ & 0.15 &  \\
        & SiO     & 4--3 & $\le 0.25$ & ... & ... &  \\
        & H$^{13}$CN & 2--1 & $\le 0.23$ & ... & ... &  \\
ON1	& NO  & $F=5/2^{-}\rightarrow3/2^{+}$  & $0.60 \pm 0.03$ & $2.25 \pm 0.12$ & 0.25 & yellow \\
        & NO  & $F=5/2^{+}\rightarrow3/2^{-}$  & $0.54 \pm 0.03$ & $2.09 \pm 0.13$ & 0.24 &  \\
        & SiO     & 4--3 & $^{a}$$3.56 \pm 0.10$ & $6.56 \pm 0.26$ & 0.51 &  \\
        & H$^{13}$CN & 2--1 & $5.94 \pm 0.07$ & $6.14 \pm 0.09$ & 0.91 &  \\
% -------------------- W43Main3 --------------------
W43Main3	& NO  & $F=5/2^{-}\rightarrow3/2^{+}$  & $1.72 \pm 0.09$ & $9.26 \pm 0.49$ & 0.17 & blue \\
        & NO  & $F=5/2^{+}\rightarrow3/2^{-}$  & $1.58 \pm 0.08$ & $9.21 \pm 0.47$ & 0.16 &  \\
        & SiO     & 4--3 & $3.40 \pm 0.13$ & $6.02 \pm 0.28$ & 0.53 &  \\
        & H$^{13}$CN & 2--1 & $^{a}$$4.48 \pm 0.13$ & $7.58 \pm 0.27$ & 0.56 &  \\
W43Main3	& NO  & $F=5/2^{-}\rightarrow3/2^{+}$  & $1.27 \pm 0.07$ & $5.08 \pm 0.36$ & 0.23 & yellow \\
        & NO  & $F=5/2^{+}\rightarrow3/2^{-}$  & $1.50 \pm 0.08$ & $4.87 \pm 0.31$ & 0.29 &  \\
        & SiO     & 4--3 & $^{a}$$10.82 \pm 0.24$ & $8.46 \pm 0.26$ & 1.20 &  \\
        & H$^{13}$CN & 2--1 & $^{a}$$12.74 \pm 0.27$ & $13.99 \pm 0.34$ & 0.86 &  \\
% -------------------- W51M --------------------
W51M   & NO & $F=5/2^{-}\rightarrow3/2^{+}$
        & $2.93 \pm 0.12$ & $10.92 \pm 0.55$ & 0.25 & blue \\

       & NO & $F=5/2^{+}\rightarrow3/2^{-}$
        & $3.37 \pm 0.10$ & $8.75 \pm 0.30$ & 0.36 & \\

       & SiO & 4--3
        & $^{a}$$6.26 \pm 0.21$ & $8.96 \pm 0.35$ & 0.66 & \\

       & H$^{13}$CN & 2--1
        & $^{a}$$12.48 \pm 0.20$ & $10.45 \pm 0.18$ & 1.12 & \\
%W51M	& NO  & $F=5/2^{-}\rightarrow3/2^{+}$  & $1.36 \pm 0.14$ & $6.74 \pm 0.70$ & 0.19 & yellow \\
%        & NO  & $F=5/2^{+}\rightarrow3/2^{-}$  & $1.49 \pm 0.10$ & $6.91 \pm 0.51$ & 0.20 &  \\
%        & SiO     & 4--3 & $33.87 \pm 0.28$ & $10.06 \pm 0.10$ & 3.16 &  \\
%        & H$^{13}$CN & 2--1 & $47.82 \pm 0.47$ & $10.73 \pm 0.12$ & 4.19 &  \\
% -------------------- G31.41+0.31 --------------------
G31.41+0.31	& NO  & $F=5/2^{-}\rightarrow3/2^{+}$  & $1.08 \pm 0.09$ & $4.84 \pm 0.50$ & 0.22 & blue \\
        & NO  & $F=5/2^{+}\rightarrow3/2^{-}$  & $1.24 \pm 0.10$ & $4.51 \pm 0.42$ & 0.26 &  \\
        & SiO     & 4--3 & $\le 0.34$ & ... & ... &  \\
        & H$^{13}$CN & 2--1 & $\le 0.48$ & ... & ... &  \\
G31.41+0.31	& NO  & $F=5/2^{-}\rightarrow3/2^{+}$  & $0.92 \pm 0.12$ & $4.07 \pm 0.67$ & 0.21 & yellow \\
        & NO  & $F=5/2^{+}\rightarrow3/2^{-}$  & $1.07 \pm 0.14$ & $5.10 \pm 0.61$ & 0.20 &  \\
        & SiO     & 4--3 & $^{a}$$7.52 \pm 0.21$ & $14.96 \pm 0.51$ & 0.47 &  \\
        & H$^{13}$CN & 2--1 & $^{a}$$9.95 \pm 0.48$ & $12.39 \pm 0.83$ & 0.75 &  \\
% -------------------- G35.20-0.74 --------------------
G35.20-0.74	& NO  & $F=5/2^{-}\rightarrow3/2^{+}$  & $0.63 \pm 0.05$ & $3.47 \pm 0.31$ & 0.17 & blue \\
        & NO  & $F=5/2^{+}\rightarrow3/2^{-}$  & $0.72 \pm 0.05$ & $3.57 \pm 0.33$ & 0.19 &  \\
        & SiO     & 4--3 & $^{a}$$3.67 \pm 0.21$ & $8.42 \pm 0.70$ & 0.41 &  \\
        & H$^{13}$CN & 2--1 & $^{a}$$8.35 \pm 0.14$ & $7.10 \pm 0.15$ & 1.11 &  \\
G35.20-0.74	& NO  & $F=5/2^{-}\rightarrow3/2^{+}$  & $0.61 \pm 0.07$ & $3.57 \pm 0.51$ & 0.16 & yellow \\
        & NO  & $F=5/2^{+}\rightarrow3/2^{-}$  & $0.59 \pm 0.08$ & $3.05 \pm 0.58$ & 0.18 &  \\
        & SiO     & 4--3 & $^{a}$$4.02 \pm 0.12$ & $8.41 \pm 0.32$ & 0.45 &  \\
        & H$^{13}$CN & 2--1 & $^{a}$$13.21 \pm 0.12$ & $8.46 \pm 0.09$ & 1.47 &  \\

\end{longtable}

 \end{appendix}

\label{lastpage}

\end{document}